%% file: main.tex
\documentclass{aa}

\usepackage{txfonts}
\usepackage{lipsum}
\usepackage{amsmath}
\usepackage{amssymb}
\usepackage{hyperref}
\usepackage{tikz}
\usetikzlibrary{arrows.meta}

\usepackage[abbreviations]{glossaries-extra}

\newabbreviation{psd}{PSD}{Power Spectral Density}
\newabbreviation[shortplural=PTAs]{pta}{PTA}{Pulsar Timing Array}
\newabbreviation[shortplural=ToAs,longplural={Times of Arrival}]{toa}{ToA}{Time of Arrival}
\newabbreviation{carma}{CARMA}{Continuous-time AutoRegressive Moving Average}
\newabbreviation{dm}{DM}{Dispersion Measure}
\newabbreviation[shortplural=GWs,longplural={Gravitational Waves}]{gw}{GW}{Gravitational Wave}
\newabbreviation{ar}{AR}{autoregressive}
\newabbreviation{ma}{MA}{moving-average}

\graphicspath{{./}{figures/}}

\input{commands}
\input{macros/macro}

\begin{document}

\title{State-space modeling and Bayesian inference for pulsar timing data with CARMA processes}

\author{Hippolyte Quelquejay Leclere\inst{1,2}\corrauth{hippolyte.quelquejayleclere@unimib.it}
        \and Luc de Montella\inst{3}\email{luc.demontella@ovgu.de}
        }

\institute{Dipartimento di Fisica “G. Occhialini”, Università degli Studi di Milano-Bicocca, Piazza della Scienza 3, I-20126 Milano, Italy
\and INFN, Sezione di Milano-Bicocca, Piazza della Scienza 3, 20126 Milano, Italy
\and Otto-von-Guericke-Universität Magdeburg: Magdeburg, Saxony-Anhalt, Germany}

\date{}

\abstract{Pulsar timing array analyses commonly model stochastic signals as Gaussian processes using truncated Fourier representations. 
In such approaches, the computational cost of the likelihood grows quadratically with the number of Fourier frequencies which itself must increase with the observation time, and the spectral shape is typically assumed to be a power law to limit the dimensionality of the model.
In this work, we propose to model the time-correlated components of the timing residuals as Gaussian Continuous-time AutoRegressive Moving Average (CARMA) processes. 
These can be cast as linear-Gaussian state-space models, for which the likelihood is evaluated with a Kalman filter at a cost linear in the number of observations. 
In this state-space framework, we demonstrate how to account for the main components of pulsar timing data, including epoch-correlated white noise, (chromatic) red noise, and timing-model errors, the latter being marginalised exactly by using a diffuse initialisation of the Kalman filter.
The CARMA orders and parameters are recovered with a product-space Markov Chain Monte Carlo sampler that explores the model orders together with the other noise parameters, using parallel tempering.
On simulated datasets, we test the recovery of white noise parameters together with the injected CARMA components and prove the flexibility of CARMA models by recovering Gaussian processes with power-law spectra. 
The method is released as an open-source Python package with a C backend, to fasten the Kalman filter recursion. 
We view the state-space formulation as a promising alternative to the standard Gaussian-process pipelines.}

\keywords{Methods: data analysis -- Methods: statistical -- (Stars:) pulsars: general}

\titlerunning{State-space models for pulsar timing noise analysis}

\maketitle
\nolinenumbers 

\section{Introduction}

Millisecond pulsars (MSPs) -- rapidly rotating neutron stars with spin periods $\lesssim 30$\,ms -- were quickly recognized as exceptional laboratories for testing General Relativity in a variety of regimes.
Radio pulsar timing, which consists of predicting and analyzing the \glspl{toa} of pulsar pulses in the radio band over many years, can notably be used to search for \gls{gw} signals in the nanohertz band by combining the observations of an ensemble of pulsars into a \gls{pta} \citep{1983ApJ...265L..39H,1990ApJ...361..300F}.
Although a definitive detection of nanohertz \glspl{gw} has yet to be claimed, several \gls{pta} collaborations have recently reported evidence for a stochastic \gls{gw} background \citep{2023A&A...678A..50E,2023ApJ...951L...8A,2023ApJ...951L...6R,2025MNRAS.536.1489M,2023RAA....23g5024X}.
Over the last decades, these collaborations have significantly improved not only their sensitivity to \gls{gw} signals but also the statistical methods employed in such searches.

Pulsar timing data analysis poses numerous challenges.
The data are unevenly sampled and heteroscedastic, and contain several time-correlated stochastic processes whose properties must be inferred jointly with the \gls{gw} signals of interest.
These noise processes most notably include the intrinsic spin noise of the pulsars and the stochastic variations of the \gls{dm} along the line of sight to each pulsar.
Because of their strong covariance with, notably, a nanohertz \gls{gw} background, an accurate modeling of these noise components is of paramount importance to avoid biased estimates and misinterpretations of \gls{pta} measurements \citep{2025A&A...694A..38F,2024ApJ...972...49L,Di_Marco_2025}.

Current pulsar timing data analysis pipelines model the time-correlated components as stationary Gaussian processes, commonly using truncated Fourier series as basis functions \citep{2013PhRvD..87j4021L, 2014PhRvD..90j4012V}.
This method thus approximates the covariance of the noise components with a low-rank representation, which enables a fast evaluation of the Gaussian likelihood.
This approach is also highly modular, as any \gls{psd} can readily be incorporated.
However, it suffers from two major limitations.
First, the numerical cost of the likelihood evaluation grows quadrically with the number of Fourier frequencies used in the expansion. 
Since the standard frequency spacing is $1/\Tobs$, the number of frequencies needed to cover a frequency band with a fixed upper bound grows linearly with $\Tobs$, so that the computational cost is expected to increase at least as $\Tobs^2$, as the observation time increases. 
Second, the truncated Fourier basis only approximates the true covariance of the process: it implicitly treats the process as periodic over $\Tobs$ and neglects the correlations between Fourier coefficients induced by the finite observation window.
For example, \citet{2026arXiv260630536Z} demonstrated the systematic likelihood errors induced by the low-rank approximation, in the case of powerlaw \gls{psd} functions.
Recent works have also highlighted these limitations and proposed improved covariance approximations \citep{crisostomi2026diagonalapprox,deng2026accuratepta}, which nevertheless still rely on low-rank representations.

State-space models offer an alternative approach to the analysis of long time series \citep{DurbinKoopmanBook2012}.
In this framework, the observed stochastic processes are assumed to be driven by underlying latent variables whose time evolution is governed by stochastic differential equations.

The main strength of the state-space representation is that, for linear-Gaussian models, the likelihood of the observations can be evaluated through the Kalman filter at a cost that scales linearly with the number of observations \citep{kalman1960new}. 
Moreover, for processes admitting such a representation, the likelihood evaluation is exact, since the Kalman recursion implicitly computes the Cholesky factorization of the true covariance matrix \citep[see, e.g., Chapter 4 of][]{DurbinKoopmanBook2012}.

In the \gls{pta} context, the use of state-space models has been advocated both for modeling the intrinsic pulsar red noise \citep{2021MNRAS.502.3113M} and for searching for continuous \citep{2024MNRAS.534.1844K} and stochastic \gls{gw} \citep{kimpson2025statespacegwb} signals at the \gls{pta} level.
However, the current implementation, available in the Python package \texttt{Argus} \citep{kimpson2025argus}, still suffers from several major limitations.
For example, timing model errors, epoch-correlated white noise and chromatic time-correlated stochastic processes are not included.
In addition, the intrinsic red noise and the \gls{gw} background can only be modeled as Ornstein-Uhlenbeck processes, which drastically restricts the range of \glspl{psd} that can be described.

In this work, we extend the state-space formalism for single-pulsar timing residual analysis in two directions: we include all noise components in the state-space formulation, and we improve the modularity of the time-correlated noise modeling.
To do so, we employ stationary Gaussian \gls{carma} processes \citep{BROCKWELL2001249}, a generic class of processes that admit a state-space representation and have closed-form \gls{psd} and autocovariance functions.
Owing to their continuous-time formulation, \gls{carma} processes naturally handle the uneven sampling of pulsar timing data.
General \gls{carma} models were first introduced in astrophysics by \citet{kelly2014flexible}, building on the seminal work of \citet{JONES1981651}, to analyze the variability of active galactic nucleus light curves.
In addition to being able to model a broad class of \glspl{psd}, \gls{carma} processes have a likelihood whose evaluation scales linearly with the number of observations and only quadratically with the dimension of the latent space \citep{JONES1981651}.
This makes them a promising fast alternative to current methods for analyzing timing residual time series, which can comprise more than $10^4$ observations.

The paper is organized as follows.
In Section~\ref{sec:state-space-model}, we briefly review the state-space formulation of time series analysis and introduce Gaussian \gls{carma} processes.
In Section~\ref{sec:pulsar-noise-application}, we explain how to model pulsar timing residuals within the state-space formalism, accounting for the different noise components.
In Section~\ref{sec:bayesian-inference}, we show how to embed this state-space formulation and \gls{carma} noise modeling in a Bayesian inference framework to obtain posterior distributions of the quantities of interest, notably the \glspl{psd} of the different processes across the \gls{pta} band.
In Section~\ref{sec:results}, we present our results and validate our framework on simulated datasets.
Finally, we discuss the advantages and limitations of our method in Section~\ref{sec:discussion}, before concluding in Section~\ref{sec:ccl}.

\section{Time series analysis with state-space model\label{sec:state-space-model}}

\subsection{Introduction to state-space model}

Suppose $\vec y = (y_1, \dots, y_n)$ is a set of noisy measurements of a random process $s$ at times $\vec t = (t_1, \dots, t_n)$, such that, $y_i = s(t_i) + n_i$, where $n_i$ is the measurement noise at time $t_i$.

A random process $s$ is said to be generated by a continuous-time state-space model when its temporal evolution can be described through a set of state variables, $\x \in \R^{p_x}$, which satisfy a first-order stochastic differential equation -- referred to as the state equation -- together with a measurement equation that links the state vector’s evolution to the observed process $s$.
In the general case, both equations may be non-linear and may include time-varying coefficients as well as a variety of Levy processes.
In this work, however, we focus on the linear case, taking equations of the form:
\begin{align}
    \dd\x(t) &= \A \x(t)\,\dd t + \e\,\dd W(t),
    \label{eq:state-eq}
    \\
    s(t) &= \bvec(t) \cdot \x(t),
    \label{eq:measurement-eq}
\end{align}
where $\A$ is the dynamics matrix of the process, $\e$ and $\bvec(t)$ are vectors of size $p_x$, and the latter is the measurement vector of the process at time $t$. 
In the following, we make the assumption that both $\A$ and $\e$ are not time-dependent.
In Eq. \eqref{eq:measurement-eq}, $\cdot$ denotes the dot product.
The stochasticity of the state vector evolution in Eq. \eqref{eq:state-eq} is due to the Wiener process\footnote{We recall that a Wiener process, $W$, is an almost surely continuous process with independent increments such that $W(0)=0$, and for $t^\prime>t$, the increment $W(t^\prime)-W(t)$ is a centred Gaussian random variable with variance $t^\prime-t$.} $W$.
The corresponding observation model is therefore
\begin{equation}
    \label{eq:obs-model-eq}
    y_i = \bvec_i \cdot \x_i + n_i,
\end{equation}
where we introduced $\bvec_i \equiv \bvec(t_i)$ and $\x_i \equiv \x(t_i)$.

By integrating Eq. \eqref{eq:state-eq}, we can translate it into a discrete-time state evolution equation, relating $\x_{i+1}$ and $\x_i$:
\begin{equation}
    \label{eq:continuous-to-discrete-state-eq}
    \x_{i+1} = \T_i \x_i + \veta_i,
\end{equation}
where we introduced the transition matrix, $\T_i \equiv e^{\A\Delta t_i}$, with, $\Delta t_i = t_{i+1} - t_i$, and the random vector,
\begin{equation}
    \label{eq:CT-state-evol-error}
    \veta_i \equiv \int_{t_i}^{t_{i+1}} e^{\A(t_{i+1} - u)} \e \,\dd W(u).
\end{equation}
We note that by linearity of Eq. \eqref{eq:continuous-to-discrete-state-eq} and since $W$ is a Wiener process, if we assume that $\x_0$ follows a multivariate Gaussian distribution, then all $\x_i$ are also Gaussian.
In addition, given Eq. \eqref{eq:continuous-to-discrete-state-eq}, their respective mean and covariance can be related using the fact that $\E{\veta_i} = \vec 0$ and
\begin{equation}
    \label{eq:eta-cov}
    \E{\veta_i\veta_i^{\dagger}} = \int_0^{\Delta t_i} e^{\A u} \e \, \e^{\:\dagger} e^{\A^{\dagger} u} \dd u,
\end{equation}
where we denote as $X^{\dagger}$, the transpose (or Hermitian conjugate if complex) of vector or matrix $X$.

Another useful property of state-space representation, which follows from Eq. \eqref{eq:continuous-to-discrete-state-eq}, is that the evolution of the state vectors, $\x_i$, is Markovian.
This property is one of the main reasons why state-space models are so valuable in time series analysis: as explained in Section \ref{subsec:kalman-likelihood}, if one additionally assumes Gaussian measurement noise, the likelihood for a given set of observations can be computed efficiently via the Kalman filter algorithm, with computational complexity $\Oc(n  p_x^3)$. 

\subsection{Continuous-time autoregressive moving average models}

In this work, we concentrate on a particular class of random processes which are referred to in the litterature as Gaussian \gls{carma} processes.
Gaussian \gls{carma} processes have the advantage of both admitting a linear-Gaussian state-space representation while also having, under specific conditions, analytic form for their \gls{psd} and auto-covariance functions.

A Gaussian \gls{carma} process of \gls{ar} order $p$ and \gls{ma} order $q$ -- denoted as $\CARMA{p}{q}$ in the following -- is defined, for $0 \leq q < p$, as the stationary solution of the stochastic differential equation \citep{10.1214/aoms/1177731234,BROCKWELL2001249},
\begin{equation}
    \label{eq:carma-sde}
    \PA(D)s(t) = \sigma\PM(D)\,D W(t),
\end{equation}
where $D$ is the differential operator with respect to time, $\sigma > 0$ scales the Wiener process $W$, and 
\begin{equation}
    \label{eq:ar-ma-polynomials}
    \PA(z) = \sum_{k=0}^p \alpha_k z^k, \quad \PM(z) = \sum_{k=0}^p \beta_k z^k,
\end{equation}
are respectively the monic ($\alpha_p = 1$) \gls{ar} polynomial of order $p$ and the \gls{ma} polynomial of order $q$ ($\beta_k = 0$ for $k > q$), verifying $\beta_0=1$.

If the $p$ complex roots, $r_k$, of the \gls{ar} polynomial $\PA$ have strictly negative real part, Eq. \eqref{eq:carma-sde} admits a stationary solution with a state-space representation given by Eqs. \eqref{eq:state-eq} and \eqref{eq:measurement-eq}, with $\x \in \R^p$, where $x_i = D^{i-1} x_1$, for $i \in \{1, \dots, p\}$.
Its dynamics matrix, $\A$, is the companion matrix of the \gls{ar} polynom $\PA$:
\begin{equation}
    \label{eq:carma-dyn-matrix}
    \A = \begin{pmatrix}
0      & 1      & 0      & \cdots & 0 \\
0      & 0      & 1      & 0 & 0 \\
\vdots &        & \ddots & \ddots & \vdots \\
0      & \cdots & 0      & 0      & 1 \\
-\alpha_0   & -\alpha_1   & -\alpha_2   & \cdots & -\alpha_{p-1}
\end{pmatrix},
\end{equation}
while $\e = (0 \,\dots\, 0 \,\sigma)^{\dagger}$ and $\bvec = \vec \beta \equiv (\beta_0 \,\dots\, \beta_{p-1})^{\dagger}$.

For the process to be stationary \citep{BROCKWELL2001249}, we also need to have for the initial state vector, $\x(0)$, 
\begin{align}
    \label{eq:carma-init-E}
    \E{\x(0)} &= \vec0,\\
    \label{eq:carma-init-cov}
    \E{\x(0)\x(0)^{\dagger}} = \V &\equiv \int_0^\infty e^{\A u} \e \;\e^{\:\dagger}  e^{\A^{\dagger} u} \dd u.
\end{align}
We note that the stationary covariance $\V$ can be used to compute Eq. \eqref{eq:eta-cov}, using
\begin{equation}
    \label{eq:cov-eta-in-V}
    \E{\veta_i\veta_i^{\dagger}} = \V - \T_i \V \T_i^{\dagger}.
\end{equation}
A property that we use in Appendix \ref{app:kalman}.

Under this assumption, a $\CARMA{p}{q}$ process have a autocovariance function of the form \citep{BROCKWELL2001249}:
\begin{equation}
    \label{eq:carma-autocov}
    C(\tau) = \sigma^2 \sum_{k=1}^p \frac{\PM(r_k)\PM(-r_k)}{\PA^\prime(r_k)\PA(-r_k)} e^{r_k |\tau|},
\end{equation}
which corresponds to a weighted sum of complex exponentials, where the \gls{ma} polynom is only affecting the weighting of the different terms.
The \gls{psd} of the process also admits a simple closed analytical form \cite{}
\begin{equation}
    \label{eq:carma-psd}
    S(f) = 2\sigma^2 \frac{|\PM(2 \pi i f)|^2}{|\PA(2 \pi i f)|^2},
\end{equation}
where the factor of $2$ arises from the one-sided convention adopted throughout this work.
According to Eq. \eqref{eq:carma-autocov}, the real part of $r_k$ measures the characteristic correlation timescale of the corresponding covariance component, whereas its imaginary part, when non-zero, sets a characteristic frequency.
Gaussian \gls{carma} models can thus represent a broad range of random processes.
In Section \ref{sec:pulsar-noise-application}, we will employ those to describe the red stochastic processes present in timing-residual time series.

\subsection{Likelihood evaluation using the Kalman filter\label{subsec:kalman-likelihood}}

Consider a state-space model of the form of Eqs.~\eqref{eq:state-eq} and \eqref{eq:obs-model-eq}, whose elements (the dynamics matrix $\A$, the input vector $\e$, the measurement vectors $\bvec_i$, the measurement-noise variances $\sigma_{n,i}^2$ and the distribution of the initial state) depend on a vector of parameters $\vec\theta$.
For a single $\CARMA{p}{q}$ process, it reduces to the coefficients of $\PA$ and $\PM$, or equivalently their roots, and the scale $\sigma$.

For any such model, the chain rule of probability gives the time decomposition
\begin{equation}
    p(\vec y_{1:n} \mid \vec\theta) = p(y_{1} \mid \vec\theta)\prod_{i=2}^{n} p(y_{i} \mid \vec y_{1:i-1}, \vec\theta),
    \label{eq:time-decom-likelihood}
\end{equation}
where $\vec y_{1:i}$ denotes the observations from time $1$ to $i$.

To evaluate each factor of Eq.~\eqref{eq:time-decom-likelihood}, we first need an initial distribution for the state, which encodes the information and uncertainty available a priori on the latent variables. We take it Gaussian, and we assume that the measurement noises are independent centred Gaussian variables, $n_i \sim \mathcal{N}(0, \sigma_{n,i}^2)$. By linearity of Eqs.~\eqref{eq:obs-model-eq} and \eqref{eq:continuous-to-discrete-state-eq}, all conditional distributions $y_i \mid \vec y_{1:i-1}$ are then Gaussian and entirely described by their mean $\hat y_i$ and variance $F_i$, so that
\begin{equation}
    p(y_{i} \mid \vec y_{1:i-1}, \vec\theta) = \frac{1}{\sqrt{2\pi F_i}} \exp\left( -\frac{(y_i - \hat y_i)^2}{2 F_i}\right).
    \label{eq:conditional_density}
\end{equation}

The Kalman filter \citep{kalman1960new} computes these two quantities recursively,  in a total time that scales linearly with the number of observations. At each step, the Gaussian distribution of the state given the past observations, described by its mean and covariance, is updated with the new observation through Eq.~\eqref{eq:obs-model-eq} and propagated to the next observation time through Eq.~\eqref{eq:continuous-to-discrete-state-eq}, so that the data progressively refine the initial distribution.

Propagating the state covariance requires, at each step, the transition matrix $\T_i = e^{\A\Delta t_i}$ and a product of the form $\T_i \textbf{M} \T_i^{\dagger}$ for some covariance matrix $\textbf{M}$ (see Eqs.~\eqref{eq:eta-cov} and \eqref{eq:cov-eta-in-V}). Both scale cubically with the state dimension, and for irregularly sampled data $\T_i$ must be recomputed at every step.
This cost can be reduced by working 
in a carefully chosen basis of the latent space \citep{JONES1981651}.
Using the eigendecomposition $\A = \U \pLambda \U^{-1}$, with $\pLambda$ the diagonal matrix of the roots of $\PA$ (the eigenvalues of the companion matrix of Eq.~\eqref{eq:carma-dyn-matrix}), by considering,
\begin{equation}
    \label{eq:carma-rotated-basis}
    \xtilde = \U^{-1}\x, \; \btilde^{\dagger} = \bvec^{\:\dagger}\U,
\end{equation}
it can be shown that the rotated measurement vector components take the simple form\footnote{$r_l^\star$ denotes the complex conjugate of $r_l$.},
\begin{equation}
    \label{eq:btilde-expr}
    \texttt{b}_l = \prod_{k=1}^q \left(1 - \frac{r_l^\star}{r_{{\rm M}, k}}\right) \propto \PM(r_l^\star),
\end{equation}
introducing, $\vec r_{\rm M}$, the roots of the \gls{ma} polynomial. 
We note that the normalization of Eq. \eqref{eq:btilde-expr} is arbitrary.
In addition, for a \gls{carma} process, the rotated stationary covariance, $\Vtilde = \U^{-1} \V \left(\U^{-1}\right)^{\dagger}$, associated with $\A$ (see Eq. \eqref{eq:carma-init-cov}) -- which is used for initialization -- can be obtained from the \gls{ar} roots using:
\begin{align}
    \label{eq:Vtilde-for-carma}
    \texttt{V}_{kl} &= - \frac{\texttt{e}_k \texttt{e}_l^\star}{r_k + r_l^\star},\\ 
    \label{eq:J-for-carma}
    \texttt{e}_k &= \left( \U^{-1} \e \right)_k = \frac{\sigma}{\prod_{l \neq k} \left(r_k - r_l\right)}.
\end{align}

In this basis, the transition matrix becomes the diagonal matrix $\Ttilde_i = e^{\pLambda \Delta t_i}$, which requires no matrix exponential, and the covariance propagation becomes element-wise. 
The per-step cost thus drops from cubic to quadratic in the state dimension.
The full Kalman recursion in this rotated basis is given in Appendix~\ref{app:kalman}.

Beyond filtering, which is employed for likelihood evaluation and subsequently for Bayesian inference, the state-space framework can also be used to smooth the data. Smoothing allows one to infer the time evolution of the state-space variables using the complete set of observations. Thus, given the posterior distribution of a state-space model, smoothing may be used to estimate the time-domain noise realizations of the different components. In what follows, we concentrate on filtering and the associated Bayesian inference, while additional details and examples of smoothing are provided in Appendix \ref{app:smoothing}.

\section{Analysing pulsar timing noise with state-space model\label{sec:pulsar-noise-application}}

In this study, we consider the time series of timing residuals, defined as the differences between the measured \glspl{toa} of radio pulses arriving at the solar system barycenter from a given pulsar and the \glspl{toa} predicted by a deterministic function commonly known as the timing model.
The timing model, $\mathcal{T}$, depends on a set of $\nTM$ parameters, $\thetaTM$, that parametrize the various physical delays affecting the photons’ path from emission at the pulsar to detection on Earth. 
After collecting a sufficiently large set of data (\glspl{toa}) for a given pulsar, one can obtain a phase-connected timing-model solution, $\thetaTM^\star$, which enables the definition of timing residuals for that pulsar \citep{2004hpa..book.....L}:
\begin{equation}
    \label{eq:tr-def}
    \vec y = \vec t_{\rm obs} - \mathcal{T}(\vec t_{\rm obs}, \thetaTM^\star).
\end{equation}

Of course, the timing-model function does not account for all the physical effects that influence the \glspl{toa} of radio photons.
In particular, a variety of stochastic processes are expected to leave signatures in the timing residuals, which can then be exploited to infer their statistical characteristics.
This constitutes a key step in modern \glspl{pta} approaches to \gls{gw} detection, given the strong covariance between some of these processes and the stochastic \gls{gw} background(s) anticipated in the nanohertz band.
In the next sections, we demonstrate how state-space models can be employed to model the various components expected to appear in timing residuals.

\subsection{Measurement noise}\label{sec:wn-modeling}

After a radio telescope observation of a pulsar with a given backend, a \gls{toa}, indexed by $i$, and its associated uncertainty, $\sigma_{n,i}$, are derived using a template-matching algorithm that compares the folded pulse profile with a reference pulse template \citep{1992RSPTA.341..117T}.
As explicit in Eq. \eqref{eq:obs-model-eq}, measurement errors, $n_i$, are accounted for in state-space models.
In this work, we follow the common white noise modeling adopted in the \gls{pta} litterature, and consider the $n_i$ to be centred Gaussian variables with parametrized variances.

To account for a potential mis-estimation of the template-matching error, $\sigma_{n,i}$, a rescaling parameter, commonly refered to as EFAC, is added per-backend.
In addition, since additional source of white noise are expected in timing residuals, extra variance are added in quadrature.
One of this error term arises from pulse phase jitter.
If a radiotelescope backend split the observation to produce \glspl{toa} in separate radio frequency bands, then, one expects their measurement errors to be correlated.
As a result, the measurement noise covariance matrix is modeled as
\begin{equation}
    \label{eq:measurement-noise-cov}
    N_{ij} = \EFAC_{b(i)}^2 \sigma_i^2 \delta_{ij} + \ECORR_{b(i)}^2 \delta_{e(i)e(j)},
\end{equation}
where $\EFAC_{b(i)}$ (resp. $\ECORR_{b(i)}$) is the EFAC (resp. pulse jitter, or ECORR) parameter of the backend, $b(i)$, associated with observation $i$.
The Kronecker term, $\delta_{e(i)e(j)}$, introduces the block diagonal structure of $N$, by correlating only the observations derived from the same epoch $e$.
In \gls{pta} modeling, an extra term is commonly added in quadrature to model any additional effect, referred to as EQUAD, by adding a $\EQUAD^2_{b(i)}\delta_{ij}$ term in Eq. \eqref{eq:measurement-noise-cov}.
In what follows, we include an ECORR noise term for backends that generate sub-band \glspl{toa}, whereas EQUAD is adopted for single-band backends.

However, once one must account for time-correlated pulse-jitter noise, the sequential handling of the data in Eq. \eqref{eq:time-decom-likelihood} -- as assumed by the Kalman recursion -- is no longer valid. \cite{koopmanDurbin2000} proposed an approach that makes it possible to continue using the standard Kalman recursion when the dataset contains blocks of observations with correlated measurement noise. 
The idea is to apply a rotation to the data and measurement vectors for the correlated observations, thereby moving to a representation in which the measurement-noise components become uncorrelated. 
Specifically, the measurement-noise covariance matrix for a given epoch $e$, observed with backend $b$ (with $n_e$ sub-band \glspl{toa}), is\footnote{For clarity, we ignore the possible EQUAD parameter here.} $\Ne = \EFAC_b^2 \pmb{\sigma}_{n,e} + \ECORR_b^2 \textbf{1}$, where $\pmb{\sigma}_{n,e} = \text{diag}(\sigma_{n, 1}, \dots, \sigma_{n, n_e})$ collects the measurement uncertainties of the epoch’s \glspl{toa}, and $\textbf{1}$ denotes an $n_e \times n_e$ matrix whose entries are all $1$. 

By diagonalizing $\Ne$, using
\begin{equation}
    \label{eq:N-diagonalization}
    \tNe = \Rote \Ne \Rote^{\dagger},
\end{equation}
the rotated observation model of Eq. \eqref{eq:obs-model-eq} reads
\begin{equation}
    \label{eq:rotated-obs-eq}
    \textsc{y}_{e, i} = \vec{\textsc{b}}_{e, i} \cdot \x_{e, i} + \textsc{n}_{e, i},
\end{equation}
where,
\begin{align}
    \label{eq:ecorr-rot-obs}
    \textsc{y}_{e, i} &= \sum_{j=1}^{n_e}R_{e,ij} y_{e, j}, \\
    \label{eq:ecorr-rot-meas-vec}
    \vec{\textsc{b}}_{e, i} &= \Rote \vec{b}_{e, i},
\end{align} 
are the rotated observations and measurement vectors  of epoch $e$, respectively.
In this basis, the measurement errors, $\vec{\textsc{n}}_{e} = \Rote \vec{n}_{e}$, are uncorrelated, since they verify,\footnote{$\vec X \sim \mathcal{N}(\vec \mu, \pmb{\Sigma})$, denotes a multivariate Gaussian variable with mean $\vec \mu$ and covariance $\pmb{\Sigma}$.} $\vec{\textsc{n}}_{e} \sim \mathcal{N}(\vec 0, \tNe)$.
As detailed in Appendix \ref{app:ecorr}, rotation matrices for epochs containing two sub-band \glspl{toa} can be derived analytically, whereas epochs with a larger number of \glspl{toa} can be handled via numerical evaluation.
Given a specific parameter set, the Kalman recursion in Appendix \ref{app:kalman} can be run with the rotated observations, measurement vectors, and measurement-noise covariance matrices to obtain the corresponding likelihood. 
We further note that when the white-noise parameters are held fixed in the analysis, there is no need to recompute the rotation matrices or the rotated per-epoch measurement-noise covariance of Eq. \eqref{eq:N-diagonalization}.

\subsection{Timing model errors}\label{subsec:tm-errors}

The initial set of timing model parameters, $\thetaTM^\star$, used to construct timing residuals, are expected to be biaised by all the processes unaccounted for during the timing model fitting procedure.
Still, we expect this initial guess to be sufficiently close to the true timing solution, $\thetaTMtrue$, for the residuals induced by timing model errors to be well approximated by a linear expansion of the timing model function \citep{2006MNRAS.372.1549E}:
\begin{equation}
    \label{eq:tm-error-residuals}
    y_{{\rm TM}, i} = \left(\MTM \epsTM\right)_i,
\end{equation}
where $\MTM$, of size $n \times \nTM$, is the design matrix, defined as $M_{{\rm TM}, ij} = \frac{\partial \mathcal{T}}{\partial \theta_{{\rm TM}, j}}(t_i, \thetaTM^\star)$, and $\epsTM$ collects the timing model errors along each parameter.

To model timing model errors in the state-space framework, we consider the timing model errors to be our latent variables\footnote{In the rest of the paper, $Q_C$, denotes the quantity $Q$ associated with the timing residuals component $C$.}: $\x_{\rm TM} = \epsTM$.
By identifying Eq. \eqref{eq:obs-model-eq} and Eq. \eqref{eq:tm-error-residuals}, we see that the timing model measurement vectors are simply the columns of the pulsar design matrix $\MTM$, such that, $\bvec_{{\rm TM}, i} = M_{{\rm TM}, i\cdot}$.
Since the timing model errors are fixed across observations, their evolution equation reads $\x_{{\rm TM}, i+1} = \x_{{\rm TM}, i}$, meaning that $\A_{\rm TM} = \textbf{0}$ and $\vec e_{\rm TM} = \vec 0$, using the notations of Eq. \eqref{eq:state-eq}.
We note that although the timing model errors are not updated in the evolution step of the Kalman recursion (see Eq. \eqref{eq-app:evol-step}), they are updated based on the innovations derived from new observations (see Eq. \eqref{eq-app:update-from-innov}).

However, to evaluate the likelihood within the state-space framework, one must specify an initial state for the latent variables. 
We adopt an improper, centred Gaussian prior with infinite variance for the initial state, $\x_{{\rm TM}, 1} = \epsTM$. 
We note that this choice is analogous to the treatment of timing-model errors in the Gaussian-process formalism described in \citet{2013MNRAS.428.1147V,2014PhRvD..90j4012V}.

Within the state-space model, this can be handled analytically by setting the initial covariance of the latent state to\footnote{We define as $\textbf{I}_n$, the identity matrix of size $n$.} $\kappa \textbf{I}_{\nTM}$ in the standard Kalman recursion and then taking the limit $\kappa \rightarrow +\infty$. This leads to the diffuse Kalman filter recursion, originally derived in \cite{deJongDiffuse} and later refined by \cite{exactDiffuseKoopman} to obtain the exact initial Kalman filter formulation. For comprehensive guidance on implementing the exact initial Kalman filter, we refer readers to the Chapter 5 of  \cite{DurbinKoopmanBook2012} and Appendix \ref{app:kalman}.

\subsection{Pulsar spin noise}

Although millisecond pulsars have very stable spin periods, they are expected to be subject to random fluctuations, imprinting red stochastic signals in timing residuals.
The exact origin and therefore modeling of this process is still an open question.
In standard \gls{pta} analysis, it is usually modelled as a stationary Gaussian process with a truncated (at both low and high frequency ends) powerlaw \gls{psd}, with unknown amplitude and spectral index.

In this work, we assume that the timing residuals induced by spin noise (SN) can be described by a Gaussian \gls{carma} process whose order is not known a priori.
Accordingly, our analysis treats both the \gls{carma} order, $(p_{\rm SN}, q_{\rm SN})$, and the corresponding parameters (the roots of the \gls{ar} and \gls{ma} polynomials and the scale parameter $\sigma_{\rm SN}$) as free variables, which we marginalize over numerically (see Section \ref{sec:bayesian-inference}).
From Eq. \eqref{eq:obs-model-eq}, the timing residuals contribution from spin noise fluctuations therefore read
\begin{equation}
    y_{{\rm SN}, i} = \vec \beta_{\rm SN} \cdot \x_{{\rm SN}, i}.
\end{equation}
We recall that, since modelled by a \gls{carma} process, the spin noise measurement vectors, $\bvec_{{\rm SN}, i}$, are given by the coefficients of the \gls{ma} polynomial, $\vec \beta_{\rm SN}$, and thus does not depend over $i$.
Finally, the rotated dynamics matrix of the process $\pLambda_{\rm SN}$, required for the efficient likelihood evaluation (see Section \ref{subsec:kalman-likelihood}), is computed from the set of \gls{ar} roots considered.

We note that in addition to spin noise, a red stochastic \gls{gw} background process is also expected to be present in pulsar timing residuals.
The latter could be modelled by an extra Gaussian \gls{carma} process.
However, when analysing single pulsar timing data, it is fully degenerate with the spin noise process.
We therefore consider only one achromatic (i.e., non-radio-frequency dependent) \gls{carma} process in our data model in the rest of the paper.

\subsection{Dispersion measure variations}

On their way to Earth, radio pulses travel through several ionized media that, through dispersion, modify the pulses’ group velocity. 
The resulting dispersion delay scales with the line-of-sight integral of the free-electron density to the pulsar, i.e., the \gls{dm} \citep{2020arXiv200702886K}, which, due to the varying pulsar line-of-sight, vary over time. 
While part of this variability is accounted for by fitting a deterministic \gls{dm} term in the timing model (typically a quadratic function), remaining \gls{dm} inaccuracies, $\dDM(t)$, produce chromatic timing residuals \citep[see e.g.][]{2010arXiv1010.3785C},
\begin{equation}
    \label{eq:DM-timing-res}
    y_{\rm DM, i} \simeq 2.117 \:\text{ms} \left( \frac{1400 \: \text{MHz}}{\nu_i}\right)^2 \frac{\dDM_i}{1 \: \text{pc}.\text{cm}^{-3}},
\end{equation}
that scale with the central radio frequency, $\nu_i$, associated with the observation.

As for the spin noise component, we model the stochastic \gls{dm} variation, $\dDM$, using a Gaussian \gls{carma} process with an unknown order $(p_{\rm DM}, q_{\rm DM})$, such that
\begin{equation}
    \dDM_i = \vec\beta_{\rm DM}\cdot \x_{{\rm DM}, i}
\end{equation}
To model dispersion-induced timing residuals, one can use Eq. \eqref{eq:DM-timing-res} to rescale the measurement equation by a frequency-dependent weight function, $\gDM$.
This yields observation-dependent timing residuals measurement vectors:
\begin{align}
    \label{eq:weight-function-def-dm}
    \bvec_{{\rm DM}, i} &=  \gDM(\nu_i) \vec\beta_{\rm DM}\\
    &\simeq 2.117 \:\text{ms} \, \left(\frac{1400 \:\text{MHz}}{\nu_i}\right)^2 \vec\beta_{\rm DM}.
\end{align}

Although a power-law \gls{dm} spectrum of spectral index $11/3$ is predicted by Kolmogorov turbulence in the interstellar medium \citep{2007MNRAS.378..493Y,2016ApJ...821...66L}, departure from a simple power law are observed \citep{2013MNRAS.429.2161K}.
In addition, other source of \gls{dm} variation -- such as the solar wind, or (quasi-)periodic kinetic component -- can induce \gls{dm} variation yielding more complex total power spectrum.
The flexibility of our modeling framework is therefore relevant to pulsar timing analysis, especially since an accurate whitening of dispersion variation timing residuals is essential for an accurate characterization of the nanohertz \gls{gw} background \citep{2026A&A...709A.256F}.

\subsection{Other chromatic processes}

Beyond dispersion, additional radio-frequency-dependent processes are expected to induce time-correlated pulsar timing residuals, for instance through scattering variations \citep{2010arXiv1010.3785C}.
Recent progress has been made in the characterisation and estimation of these effects in pulsar timing datasets \citep[see e.g.][]{2025A&A...704A.109I,2025MNRAS.544.2795K}.
While these chromatic contributions are not the focus of the present work, we note that they can be readily incorporated within our framework by adopting weight functions, $g_X$, as in Eq. \eqref{eq:weight-function-def-dm}, but choosing different chromatic indices to capture other possible radio-frequency dependences.

\subsection{Deterministic signals}

Deterministic features may also appear in pulsar timing residuals.
These can be associated with specific (often chromatic) timing events in a given pulsar, for example, exponential dips\footnote{Exponential dips refer to step-like variation in the timing residuals followed by an exponential recovery.} or an abrupt change in the pulsar’s pulse profile \citep{2018ApJ...861..132L, 2021MNRAS.507L..57S}.
At the level of \gls{pta} analysis, deterministic \gls{gw} signals from individual supermassive black hole binaries can also be searched for \citep{2024A&A...690A.118E,2023ApJ...951L..50A}.

In such settings, the data model, $y_i = \sum_{d} s_d(t_i, \vec\theta_{d}) + \bvec_i \cdot \x_i + n_i$, includes a collection of deterministic templates $s_d$, each depending on a set of parameters $\vec\theta_d$.
These deterministic contributions can then be searched for -- alongside the other noise terms -- by defining $r_i = y_i - \mu_i$, where $\mu_i \equiv \sum_d s_d(t_i, \vec\theta_{d})$, and by using the latter as observations in the Kalman recursion.

\subsection{The full state-space model}

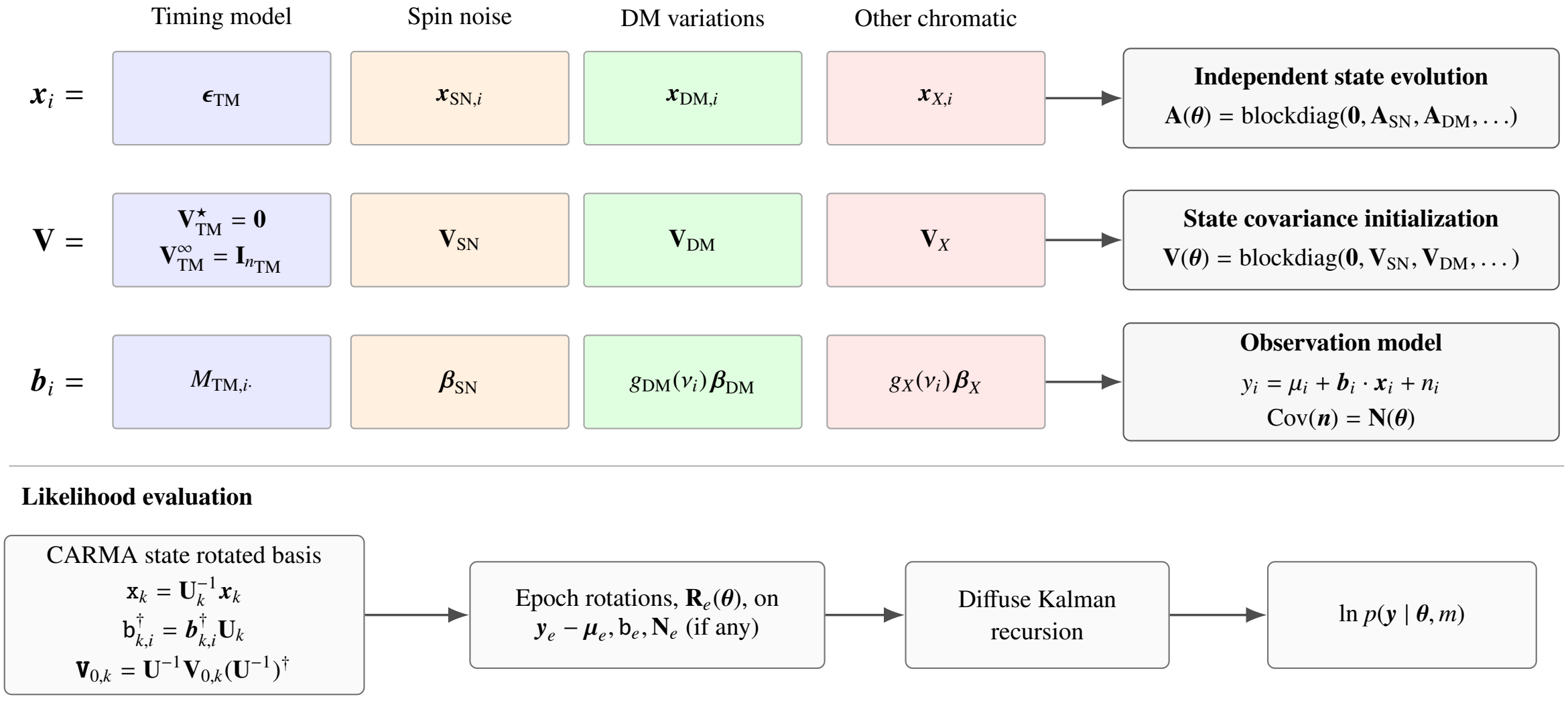
\begin{figure*}[t]
\centering
\begin{tikzpicture}[
    >=Latex,
    seg/.style={draw=black!35, rounded corners=1pt, align=center,
        minimum width=2.15cm, minimum height=0.92cm,
        inner sep=2pt, font=\scriptsize},
    result/.style={draw=black!65, fill=black!3, rounded corners=2pt,
        align=center, minimum width=4.3cm, minimum height=0.98cm,
        inner sep=3pt, font=\scriptsize},
    stagebox/.style={draw=black!55, fill=black!2, rounded corners=2pt,
        align=center, minimum height=1.05cm, inner sep=3pt,
        font=\scriptsize},
    flow/.style={->, draw=black!70, line width=0.65pt}
]
\node[font=\scriptsize] at (0,0.79) {Timing model};
\node[font=\scriptsize] at (2.35,0.79) {Spin noise};
\node[font=\scriptsize] at (4.65,0.79) {DM variations};
\node[font=\scriptsize] at (7.05,0.79) {Other chromatic};

\node[font=\small, anchor=east] at (-1.23,0) {$\x_i=$};
\node[seg, fill=blue!9]   (xtm) at (0,0) {$\epsTM$};
\node[seg, fill=orange!12](xsn) at (2.35,0) {$\x_{{\rm SN},i}$};
\node[seg, fill=green!12] (xdm) at (4.65,0) {$\x_{{\rm DM},i}$};
\node[seg, fill=red!9]    (xch) at (7.05,0) {$\x_{X,i}$};
\node[result] (dyn) at (11.05,0)
    {\textbf{Independent state evolution}\\[3pt]
     $\A(\vec\theta)=\operatorname{blockdiag}(\textbf{0},\A_{\rm SN},\A_{\rm DM},\ldots)$};
\draw[flow] (xch.east) -- (dyn.west);

\node[font=\small, anchor=east] at (-1.23,-1.40) {$\V=$};
\node[seg, fill=blue!9]   (vtm) at (0,-1.40) {$\V_{\rm TM}^\star = \textbf{0}$\\[2pt]
$\V_{\rm TM}^{\infty} = \textbf{I}_{\nTM}$};
\node[seg, fill=orange!12](vsn) at (2.35,-1.40)
    {$\V_{\rm SN}$};
\node[seg, fill=green!12] (vdm) at (4.65,-1.40)
    {$\V_{\rm DM}$};
\node[seg, fill=red!9]    (vch) at (7.05,-1.40)
    {$\V_X$};
\node[result] (init) at (11.05,-1.40)
    {\textbf{State covariance initialization}\\[3pt]
     $\V(\vec\theta)=\operatorname{blockdiag}(\textbf{0}, \V_{\rm SN}, \V_{\rm DM}, \dots)$};
\draw[flow] (vch.east) -- (init.west);

\node[font=\small, anchor=east] at (-1.23,-2.8) {$\bvec_i=$};
\node[seg, fill=blue!9]   (btm) at (0,-2.8) {$M_{{\rm TM},i\cdot}$};
\node[seg, fill=orange!12](bsn) at (2.35,-2.8)
    {$\vec\beta_{\rm SN}$};
\node[seg, fill=green!12] (bdm) at (4.65,-2.8)
    {$g_{\rm DM}(\nu_i)\,\vec\beta_{\rm DM}$};
\node[seg, fill=red!9]    (bch) at (7.05,-2.8)
    {$g_X(\nu_i)\,\vec\beta_X$};
\node[result] (obs) at (11.05,-2.8)
    {\textbf{Observation model}\\[3pt]
     $y_i=\mu_i+\bvec_i\cdot\x_i+n_i$\\[2pt]
     $\operatorname{Cov}(\vec n)=\textbf{N}(\vec\theta)$};
\draw[flow] (bch.east) -- (obs.west);

\draw[draw=black!30, thin] (-2.1,-3.63) -- (13.25,-3.63);
\node[anchor=west, font=\scriptsize\bfseries] at (-2.1,-3.93)
    {Likelihood evaluation};
\node[stagebox, minimum width=3.55cm] (basis) at (-0.37,-5.1)
    {CARMA state rotated basis\\[2pt]
     $\xtilde_k=\U_k^{-1}\x_k$\\[1pt]
     $\btilde_{k,i}^{\dagger}=\bvec_{k,i}^{\dagger}\U_k$\\[1pt]
     $\Vtilde_{0, k} = \U^{-1} \V_{0, k} (\U^{-1})^{\dagger} $};
\node[stagebox, minimum width=3.50cm] (epoch) at (4.2,-5.1)
    {Epoch rotations, $\Rote(\vec\theta)$, on \\
    $\vec y_e - \vec\mu_e, \btilde_e, \textbf{N}_e$ (if any)};
\node[stagebox, minimum width=2.60cm] (kalman) at (8.05,-5.1)
    {Diffuse Kalman \\[1pt]
     recursion};
\node[stagebox, minimum width=2.65cm] (loglike) at (11.65,-5.1)
    {$\ln p(\vec y\mid\vec\theta,m)$};
\draw[flow] (basis.east) -- (epoch.west);
\draw[flow] (epoch.east) -- (kalman.west);
\draw[flow] (kalman.east) -- (loglike.west);
\end{tikzpicture}
\caption{Assembly and likelihood evaluation for a given selection of active noise components and \gls{carma} orders, $m$.
The state-space vector, $\x_i$, and the corresponding measurement vector, $\bvec_i$, are formed by concatenating the respective vectors from each model component.
Consequently, the latent-variable initial covariance $\V$ and the dynamics matrix $\A$, take block-diagonal structures, each formed by the corresponding matrices of the individual components.
To enable an efficient computation of the Kalman filter, we operate in the rotated state-space basis of the \gls{carma} components, which diagonalizes the \gls{carma} dynamics matrices, $\A_k$.
Before applying the Kalman filter to evaluate the likelihood, per-epoch rotations are applied to decorrelate noise that is correlated within each epoch.}
\label{fig:full-model-scheme}
\end{figure*}

For a given data model, with a fixed set of model components and \gls{carma} orders for each stochastic component, we construct a general state-space model by concatenating the state-space representations of each model component. 
The different operations involved are summarized in Figure~\ref{fig:full-model-scheme}. 

Since the components are assumed to be independent, each state block propagates independently between each observation, giving a block-diagonal transition matrix and process-noise covariance. 
We recall that the \gls{carma} blocks start from their respective stationary distributions (in the rotated basis of Eq. \eqref{eq:carma-rotated-basis}), while the static timing-model errors are given a diffuse initialisation, as described in Section~\ref{subsec:tm-errors}.
At each observation, the state vectors are combined by a single measurement vector, $\bvec_i$, given by the concatenation of each component measurement vector. 
If the data model contains per-epoch correlated noise, we recall that the latter correspond to the measurement vectors obtained after applying the per-epoch rotations of Eq. \eqref{eq:ecorr-rot-meas-vec}.
The likelihood can then be evaluated from the (diffuse) Kalman recursion of Appendix \ref{app:kalman}, allowing one to perform Bayesian inference on pulsar timing data.

\section{\textbf{Bayesian inference with state-space models}}
\label{sec:bayesian-inference}

In this work, we are interested in computing the posterior distribution, $p(\vec\theta \mid \vec y)$, of the model parameters, $\vec\theta$, underlying a set of timing data, $\vec y$.
Having established the likelihood function (Section~\ref{sec:state-space-model}) associated with a given data model (Section~\ref{sec:pulsar-noise-application}), what remains is to define precisely the parameters we sample over, their respective prior distributions, and how to sample the induced joint posterior distribution.

As shown in Section~\ref{sec:pulsar-noise-application}, the timing residuals data model is expected to contain multiple \gls{carma} components, to account for various red noise processes.
For $K$ \gls{carma} components, we denote as $m \equiv \big((p_1,q_1), \dots, (p_K,q_K)\big)$, the components' order, with $(p_k,q_k) = (0,0)$ denoting an absent component.
This combination of orders is a priori unknown.
Contrary to the two-step approach of \cite{kelly2014flexible}, in which an information criterion -- such as the Akaike information criteria -- is first used to select each $(p,q)$, after which a Bayesian inference is performed conditional on that order, we treat $m$ itself as a random variable and infer its posterior jointly with the components' parameters.
This allows uncertainty in the \gls{carma} order to be propagated to quantities defined across models, such as the processes' \gls{psd}, rather than conditioning their inference on a single order selected upstream.

This is particularly important since, as emphasized in Section \ref{sec:results}, some noise processes affecting timing data are expected to exhibit, on average, power-law \gls{psd} with non-even spectral index.
A behaviour that \gls{carma} processes, given Eq. \eqref{eq:carma-psd}, cannot model asymptotically, since, their \gls{psd} scale as, $S(f) \propto_{f \to +\infty} f^{2(q-p)}$.
It therefore appears that fixing the order for such process, will induce a systematic bias in the asymptotic behaviour of its \gls{psd}.

We denote $\thetacarma = (\vec{\theta}_1, \dots, \vec{\theta}_K)$, where each $\vec{\theta}_k$ collects the parameters of \gls{carma} component $k$. 
Because the order of each component is unknown and changes throughout the sampling procedure, $\vec{\theta}_k$ is a vector of varying size, matching the currently sampled component order $(p_k,q_k)$.
Doing so, however, would require reversible-jump proposals as originally proposed in \cite{green1995reversible}.
Instead, in this work, we fix the size of each $\vec{\theta}_k$ once and for all, to accommodate the largest order, $p_{k, \max}$, considered for that component.
We therefore sample the parameter space associated with $\thetacarma$, using a product-space approach \citep{carlin1995bayesian, godsill2001}: while
$\thetacarma$ is of fixed-dimension throughout, the order, $m$, acts as an indicator selecting which of its entries are \emph{active} (contributing to the likelihood evaluation) and which are not.
We refer to the latter as \emph{ghost} parameters.

This formalism therefore requires a choice for the pseudo-priors of the ghost coordinates for each possible order combination $m$.
The choice of pseudo-priors is arbitrary and does not affect the target joint posterior of $m$ and $\thetacarma$.
However, the efficiency of the sampler can be severely impacted since the pseudo-priors can be poorly suited to explore efficiently the different dimensions.
In this work, we take it to be their prior distributions when they are active parameters.

Bayesian inference then amounts to sampling the joint posterior over parameters and model orders,
\begin{equation}
    p(\vec{\theta}, m \mid \vec{y}) \propto p(\vec{y} \mid \vec{\theta}, m)\, \pi(\thetacarma \mid m)\, \pi(m) \pi(\thetanocarma),
\end{equation}
where $\vec\theta = \thetacarma \cup \thetanocarma$ is the concatenation of the \gls{carma} components parameters with the rest of the model parameters $\thetanocarma$.
We recall that $\pi(\thetacarma \mid m)$ is the product of the prior on the active coordinates and the pseudo-prior on the ghost ones \citep{carlin1995bayesian}.

Note that the \gls{carma} state coordinates are generally not the physical quantities of interest.
We instead interpret the processes they induce, through their time-domain realisations and \glspl{psd}, which are the principal focus of Section~\ref{sec:results}.

\subsection{Parameterisation}

For the Bayesian inference, the \gls{ar} and \gls{ma} polynomials are parametrised through their roots rather than their coefficients, so that $\vec{\theta}_k = (\vec r_k \; \vec r_{{\rm M}, k} \; \sigma_k)$, where $\vec r_k$ (resp. $\vec r_{{\rm M}, k}$) is of size $p_{k, \max}$ (resp. $p_{k, \max} - 1$). 
This choice serves two purposes. 
For the \gls{ar} polynomial, it allows stationarity to be easily enforced, while for the \gls{ma} polynomial, it provides a convenient way to impose the minimum-phase convention required for identifiability. 
Indeed, the \gls{psd} (Eq.~\eqref{eq:carma-psd}) depends on the \gls{ma} polynomial only through $|P_{\rm M}(2\pi i f)|^2$, which is unchanged when a root is reflected across the imaginary axis, so we only keep \gls{ma} roots in the left half of the complex plane \citep{kelly2014flexible}.

In addition, the sampled \gls{ar} roots are directly available for constructing the diagonal representation used in the Kalman recursion (see Appendix~\ref{app:kalman} and Eqs. \eqref{eq:btilde-expr}, \eqref{eq:Vtilde-for-carma} and \eqref{eq:J-for-carma}), avoiding repeated root finding at each likelihood evaluation.
As in \citet{kelly2014flexible}, we also reject proposals whose roots are too near one another, since this can lead to ill-conditioning of the quantities required by the Kalman recursion (see e.g. Eq.~\eqref{eq:J-for-carma}).

Since the \gls{ar} and \gls{ma} polynomials are real, their roots come as complex-conjugate pairs, with a single real root appearing in the case of uneven polynomial order. 
We parametrize the conjugate pairs as\footnote{Note that the \gls{carma} root parametrisation is expressed in $\ln$ units, whereas the latest pipeline version uses a $\log$ parametrisation.} $(\ln\gamma, \, \ln\omega) \mapsto -\gamma \pm i\omega$, while an unpaired root is parameterised as $\ln\gamma \mapsto -\gamma$. 
We assume no prior knowledge of the timescales and amplitudes involved, and thus take uniform priors on $\ln\gamma$, $\ln\omega$ and $\ln\sigma^2$, which favour no particular scale. 
The bounds are chosen so that the frequency $\omega/2\pi$ ranges from about $1/(50 \times T_{\rm span})$ up to the Nyquist frequency of the typical cadence.
We use the same scales to bound $\gamma$, and we set the bounds on $\sigma^2$ around the variance of the residuals. 
Since $\gamma > 0$, this enforces every \gls{ar} root to have a negative real part, exactly as required for stationarity.
The prior bounds used in Section \ref{sec:results} are compiled in Table \ref{tab:priors}.

\begin{table}[ht]
    \centering
    \caption{Prior bounds adopted for the white noise and \gls{carma} model parameters.}
    \label{tab:priors}
    \begin{tabular}{lc}
        \hline
        \textbf{Parameter} & \textbf{Prior range} \\
        \hline
        $\mathrm{EFAC}$       & $[0.25, 4.0]$ \\
        $\log(\mathrm{EQUAD} / \mu\text{s})$ & $[-4.0, 3.0]$ \\
        $\log(\mathrm{ECORR} / \mu\text{s})$ & $[-4.0, 3.0]$ \\
        \hline
        $\ln \operatorname{Re}(r) / \text{yr}$ & $[-3.9, 3.9]$ \\ 
        $\ln |\operatorname{Im}(r)| / \text{yr}$ & $[-2.1, 5.8]$ \\ 
        $\ln(\sigma^2 / \mu\text{s}^2)$ & $[-10, 10]$ \\ 
        \hline
    \end{tabular}
\end{table}

\subsection{Sampler}

To sample parameters from the joint distribution of $(\vec\theta, m)$, we use Markov Chain Monte Carlo techniques using different customized Metropolis-Hastings kernels.
Each kernel is either updating the noise parameters $\vec\theta$, or the \gls{carma} components' orders $m$.
To improve mixing across posterior modes and across competing orders, we further embed this sampler in a parallel-tempering scheme \citep{geyer1991markov}, exchanging states between adjacent chains running at different temperatures $T_k$.
We employ a fixed geometric ladder of size $K$, with $T_k = 10^{k/(K-1)} \, T_{\max}$, for $k \in \{ 0, \dots, K-1\}$.

Two distinct types of moves update the order $m$.
A \emph{toggle} picks a component $k$ uniformly and switches it between absent and present, $(p,q) \to (0,0)$ or $(0,0) \to (p',q')$, where $(p',q')$ is drawn uniformly among the valid orders with $p \leq p_{\max}$.
We assign the absent order the prior weight $\pi_{0,k}=\pi\big((p_k, q_k) = (0,0)\big)$, and share the remaining weight uniformly among the valid orders. The acceptance probability of switching component $k$ on (resp. off) in a chain at inverse temperature $\rho$ is then
\begin{equation}
    \alpha = \min\left\{1,\; \left[\frac{p(\vec y\mid\vec\theta,m')}{p(\vec y\mid\vec\theta,m)}\right]^{\rho}\left(\frac{1-\pi_{0,k}}{\pi_{0,k}}\right)^{\pm1}\right\},
\end{equation}
with the exponent $+1$ for switching on and $-1$ for switching off.

An \emph{order jump} moves a component that is already present to a neighbouring order, chosen uniformly among its valid neighbours, $\text{Nei}(p,q)$, namely, the orders obtained by changing $p$ or $q$ by one or two units, or both by one unit. The neighbour sets having different sizes, the acceptance probability is,
\begin{equation}
    \alpha = \min\left\{1,\; \left[\frac{p(\vec y\mid\vec\theta,m')}{p(\vec y\mid\vec\theta,m)}\right]^{\rho}\frac{|\text{Nei}(p,q)|}{|\text{Nei}(p',q')|}\right\}.
\end{equation}

Within each chain, the order moves alternate with Metropolis updates of the active coordinates of $\vec{\theta}$. 
The proposal covariance of these updates is block-diagonal, with one block per active (component, order) pair and one for the remaining parameters. 
We adapt each block separately during the burn-in phase with the algorithm of \citet{vihola2012}, independently in each chain, and then freeze it for the sampling phase. 
Compared with using a single covariance matrix shared across all orders, this reduces the risk of poor mixing for certain orders, in particular because the interpretation of the parameters depends on the considered order.
For instance, when increasing the order of a noise component $X$ from $(1, 0)$ to $(2,0)$, the first entry of $\vec\theta_X$ becomes linked to the characteristic frequency determined by $\theta_{X, 2}$, since it now represents the real part of a complex conjugate pair of $\PA$ roots.
We note that the ghost coordinates are left unchanged by these proposals, they are instead refreshed from their prior at every sweep.

The product-space sampler as well as the Bayesian inference pipeline presented in this section have been implemented in a Python package, $\SFTname$.
In the following section, we demonstrate the performance of our inference pipeline on simulated timing residuals data.

\section{Results}\label{sec:results}

We divide the tests of our Bayesian inference pipeline into three parts.
First, we validate the modeling of epoch-correlated noise in the state-space model by applying simulation-based calibration \citep{2018arXiv180406788T} to datasets in which only white noise is both injected and searched for.
Then, we validate its capacity to recover the properties of injected \gls{carma} components in two different settings.
Finally, we investigate the recovery of power-law \gls{psd} signals by \gls{carma} models, since the latter are, to some extent, expected in pulsar timing residuals data.
The pulsar datasets analysed in this section have been generated using the \texttt{fakepta}\footnote{\href{https://github.com/mfalxa/fakepta/tree/main}{https://github.com/mfalxa/fakepta/tree/main}} Python package.
When it is incorporated into the data model, marginalization over the timing model errors relies on design matrices that account for uncertainties in the reference pulse phase, the pulsar spin period and its first derivative, a quadratic trend in the \gls{dm}, and the pulsar’s sky location.

\subsection{White noise recovery}

\begin{figure}
    \centering
    \includegraphics[width=0.85\linewidth]{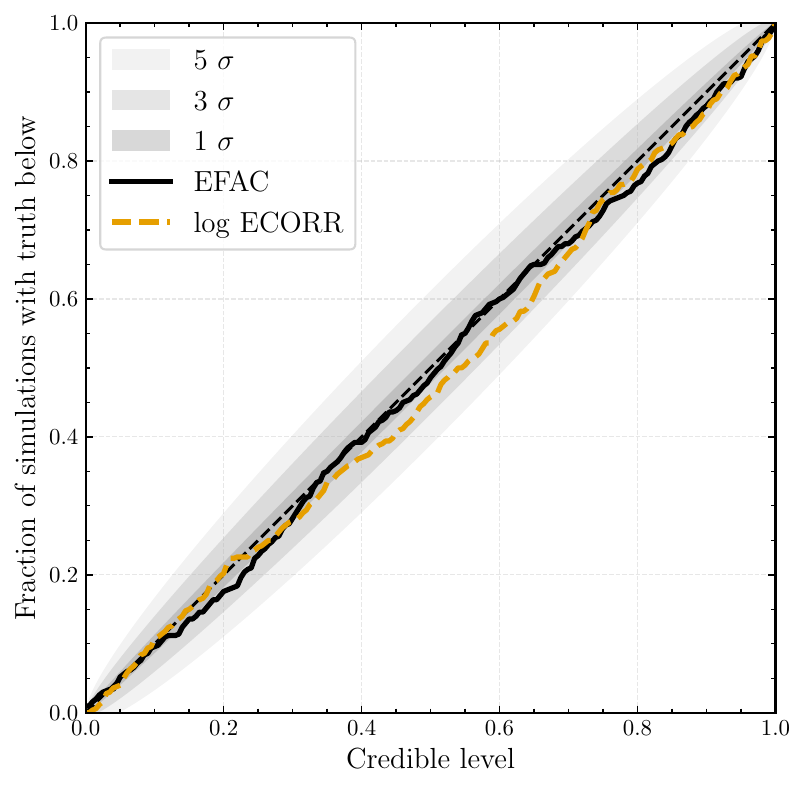}
    \caption{P-P plot used to evaluate whether the empirical quantiles of the injected white-noise parameters in the recovered posterior distribution are consistent with a uniform distribution.
    If so, the proportion of simulations in which the injected value falls below a given quantile should match that quantile, and the points should lie along the diagonal.}
    \label{fig:pp-plot-wn}
\end{figure}

In this section, we consider $412$ pulsar observations, unevenly distributed over $10$ years.
The observations are performed by a single backend which produces two \glspl{toa} per observation.
Using the notations of Section \ref{sec:wn-modeling}, we generate the residuals associated with each epoch by sampling a centred multi-variate Gaussian distribution with covariance given by $\Ne = \EFAC^2 \pmb{\sigma}_{n,e} + \ECORR^2 \textbf{1}$, where $\pmb{\sigma}_{n,e} = \text{diag}(1, 1) \:\mu$s, which depends on the EFAC ($\EFAC$) and ECORR ($\ECORR$) parameter values.

To perform simulation-based calibration, we generate $\Nsim = \NsimWNSBC$ timing residuals time series by drawing $\Nsim$ set of white noise parameters from their prior distribution (see Table \ref{tab:priors}).
We then analyse the $\Nsim$ simulated datasets using our inference pipeline, considering a data model that does not include any \gls{carma} component.
We therefore only obtain posterior samples for the white noise parameters for each simulated dataset.
With such a setup, we expect the posterior cumulative distribution function values at the injected parameters, for each parameter, to be uniformly distributed \citep{Cook01092006}.

To assess this, we generate probability–probability (P–P) plots, presented in Figure \ref{fig:pp-plot-wn}.
For each simulation and each white-noise parameter, we compute the fraction of posterior samples that lie below the injected value and check that these fractions follow a uniform distribution.
In this case, their empirical cumulative density functions in Figure \ref{fig:pp-plot-wn} should lie along the diagonal.

This behavior is observed for both the EFAC and ECORR parameters, with their corresponding curves lying within the expected confidence band.
For a more quantitative check, we additionally run a Kolmogorov–Smirnov test to assess whether we can reject the null hypothesis that the $\Nsim$ truth quantiles are drawn from a uniform distribution.
We obtain $p$-values of $\pvalueSBCEFAC$ (resp. $\pvalueSBCECORR$) for the EFAC (resp. ECORR) parameter.
We therefore find no significant sign of miscalibration in our pipeline.
We note that even when running the simulations with a data model that includes the timing model marginalization through the diffuse Kalman filter, we obtain similar results with $p$-values of $\pvalueSBCEFACTM$ and $\pvalueSBCECORRTM$ for the EFAC and ECORR parameters, respectively.
This indicates that the timing model marginalization considered here is not inducing significant bias in the white noise parameters recovery.

\begin{figure*}[t!]
    \centering
    \includegraphics[width=0.85\linewidth]{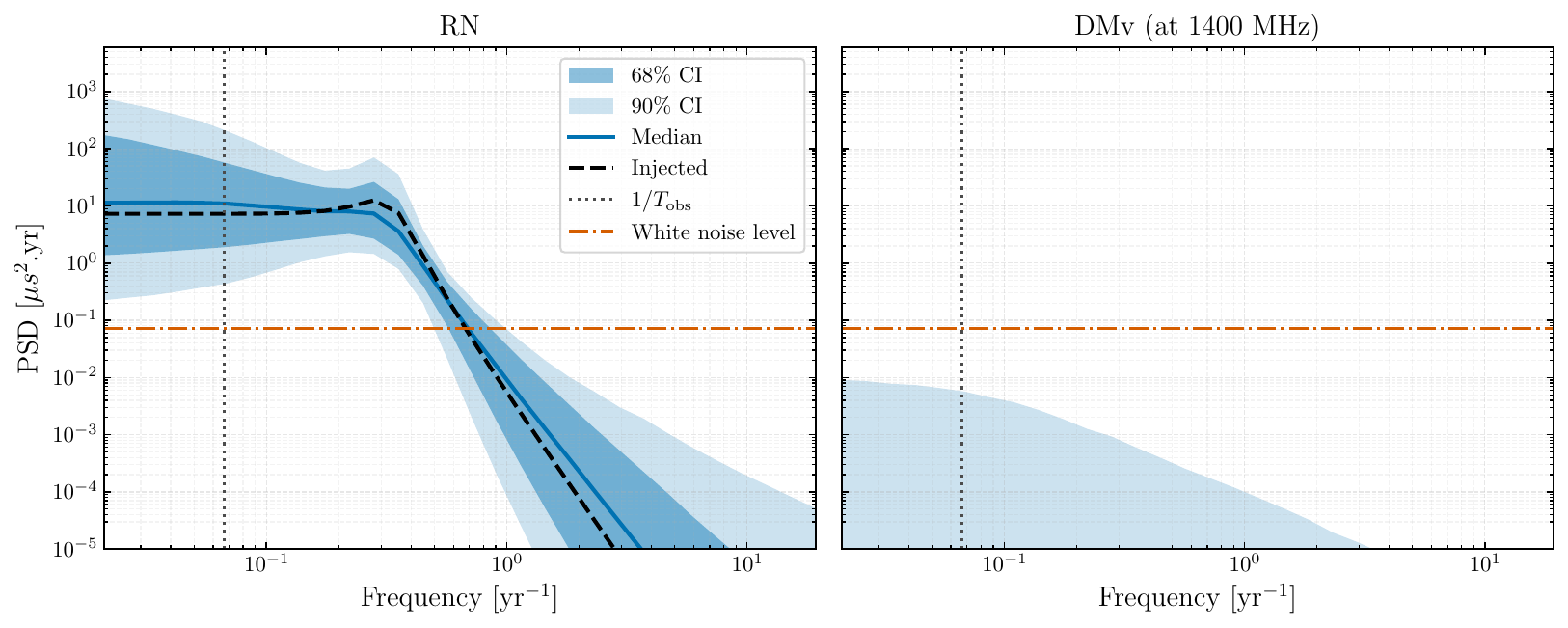}
    \caption{The data-marginalised posterior distributions of the \gls{psd} for the intrinsic red noise (left panel) and the \gls{dm} variation noise at 1400 MHz (right panel), obtained from the 50 $\CRNsim$ simulations, are shown. 
    The injected \gls{psd} functions are indicated by dashed black lines, while the 68\% and 90\% confidence intervals are shown in dark and light blue, respectively. 
    The \gls{psd} of the injected white noise component is shown as a horizontal dashed-dotted line for comparison.}
    \label{fig:dm-psd-rn}
\end{figure*}

\subsection{CARMA process recovery}

\begin{figure}
    \centering
    \includegraphics[width=0.85\linewidth]{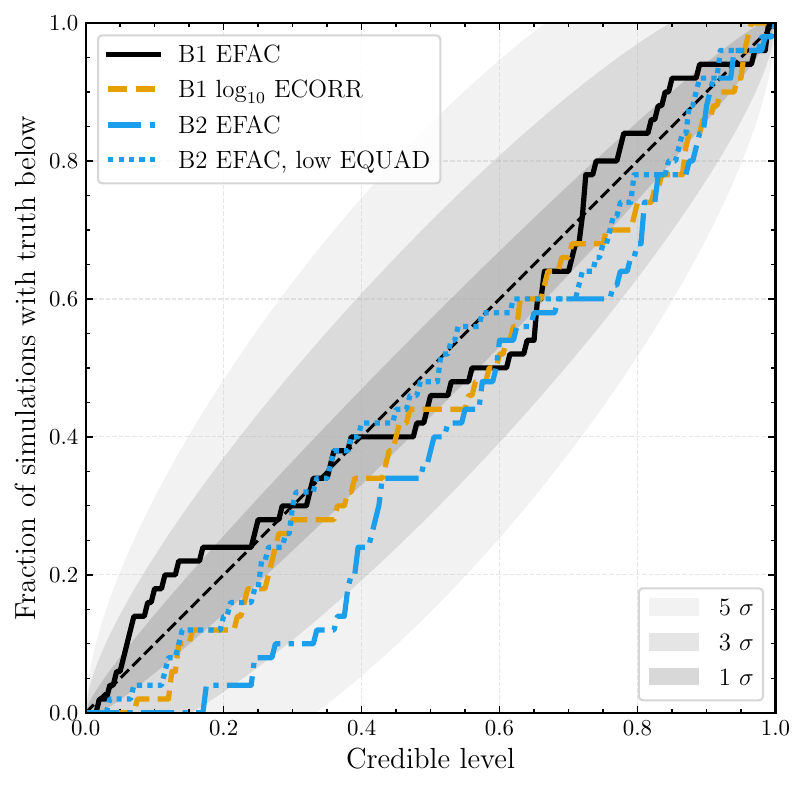}
    \caption{P-P plot of the white-noise parameters for each backend, derived from 50 $\CRNsim$ simulations. 
    Because EFAC and EQUAD are highly covariant for a backend with only single-\gls{toa} observations, the EFAC estimate for B2 appears miscalibrated.
    Nevertheless, if the prior upper limit on $\log$ EQUAD is a posteriori reduced to $-0.75$, the parameter recovery becomes unbiased (dotted line), as expected.}
    \label{fig:pp-wn+rn}
\end{figure}

Running simulation-based calibration at the level of individual \gls{carma} components is computationally very expensive.
Moreover, the discrete nature of the order parameter and the degeneracies among \gls{carma} components of different order make such an analysis difficult to interpret statistically in a robust way.
We therefore demonstrate the performance of our inference pipeline using two particular choices of \gls{carma} component parameters, which we denote in the following as the $\CRNsim$ and $\CRNDMsim$ simulations.
For each set of simulations, we simulate 50 datasets using different random seeds for the white noise and \gls{carma} components injections.
Their characteristics are listed in Table \ref{tab:sim-prop}.

The simulations $\CRNsim$ and $\CRNDMsim$ aim at demonstrating the capacity of $\SFTname$ to identify and accurately constrain the properties of \gls{carma} processes when one or multiple red noise components are present in the data.
In addition, for the $\CRNsim$ simulations, we inject non-trivial white noise parameters with an EFAC value of 1.2 for the backend observing at 2200 MHz, and an ECORR value of $\ECORR = 1 \:\mu$s for the one with observations centred at 1400 MHz.

For both simulation suites, we use the diffuse Kalman filter to marginalize over timing model errors, and search for intrinsic red noise and \gls{dm} variations using \gls{carma} components with $p_{\max} = 5$.
In $\CRNsim$, we only inject an achromatic red noise component, while in $\CRNDMsim$, we inject both (see Table \ref{tab:sim-prop}).

\begin{figure*}
    \centering
    \includegraphics[width=0.85\linewidth]{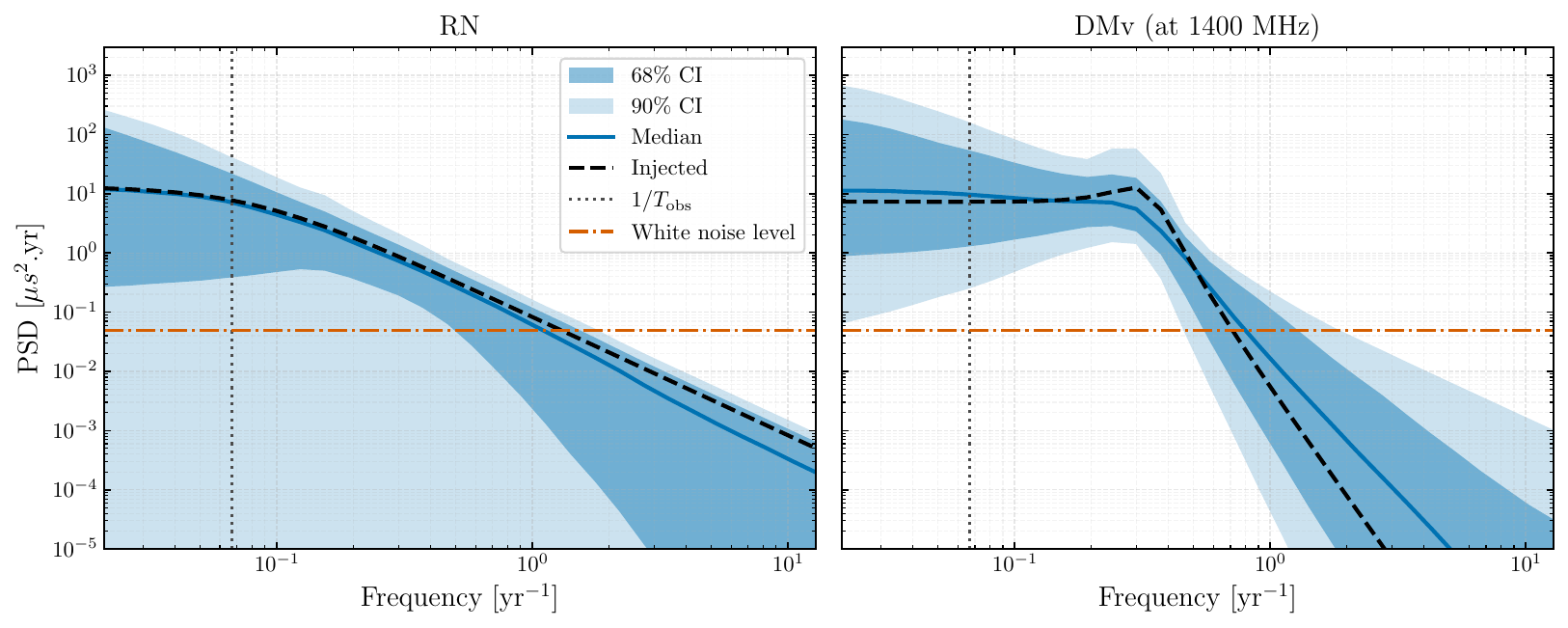}
    \caption{The data-marginalised posterior distributions of the \gls{psd} for the intrinsic red noise (left panel) and the \gls{dm} variation noise at 1400 MHz (right panel), obtained from the 50 $\CRNDMsim$ simulations, are shown. 
    The injected \gls{psd} functions are indicated by dashed black lines, while the 68\% and 90\% confidence intervals are shown in dark and light blue, respectively. 
    The \gls{psd} of the injected white noise component is shown as a horizontal dashed-dotted line for comparison.}
    \label{fig:dm-psd-rn+dm}
\end{figure*}

In Figure \ref{fig:dm-psd-rn} (resp. Figure \ref{fig:dm-psd-rn+dm}), we show the data-marginalized posterior of the \gls{psd} functions recovered for the intrinsic red noise and \gls{dm} variation noise components for the $\CRNsim$ (resp. $\CRNDMsim$) simulations.
Namely, we show the 68\% and 90\% credible intervals for the \gls{psd} estimated by drawing 500 samples from the posterior distribution for each of the 50 simulation runs.
We find that, in both simulation setups, the injected \gls{psd} falls within the 68\% confidence interval.
As expected, the uncertainties grow at frequencies below the inverse of the observation span (vertical dotted line) -- owing both to the inherent difficulty of resolving signals at such low frequencies and to the marginalization over the spin period and its derivative -- and also at high frequencies, where white noise is dominant\footnote{White noise levels are computed by Fourier transforming their covariance matrix at the injected white noise parameter values (see, for example, Eq. (26) of \citet{2019PhRvD.100j4028H}).}.

For the $\CRNsim$ simulations, the \gls{psd} recovered for the \gls{dm} variation component are mostly below the white noise level, favouring the absence of such component in the pulsar data.
We note that for posterior samples with a $(0, 0)$ order, the \gls{psd} of the component is set to 0 over the whole frequency range.
The capacity of $\SFTname$ to disentangle achromatic from chromatic noise components is also shown in Figure \ref{fig:dm-psd-rn+dm} where the different \gls{psd} functions are recovered for both components.

However, we note that the recoveries of the bumped \gls{psd} functions in both $\CRNsim$ and $\CRNDMsim$ seem to slightly underestimate the power at the bump systematically. 
The median of the estimated \glspl{psd} being typically a factor 2 below the injected value.
We interpret these findings as a fundamental constraint in reconstructing stochastic signals whose characteristic frequencies produce only a small number of oscillation cycles within the observing span.
Notably, we observe a comparable underestimation even when the measurement noise is reduced by a factor of $2$, whereas increasing the observing duration by a similar factor enables a significantly improved reconstruction of the injected bump.

Finally, in Figure \ref{fig:pp-wn+rn}, we show the recovery of the white noise parameters for the $\CRNsim$ simulations. 
We find no evidence of miscalibration for the first backend (B1), which produces two \glspl{toa} per epoch and is therefore sensitive to ECORR. 
However, because the injected white-noise parameters in the $\CRNsim$ configuration were fixed to predetermined values, the recovered EFAC for the second backend (B2 in Figure \ref{fig:pp-wn+rn}) appears biased.  
This apparent bias is a consequence of the strong covariance between the EFAC and EQUAD parameters, since the likelihood is sensitive only to the variance of the timing residuals given by Eq. \eqref{eq:measurement-noise-cov}.  
For a backend producing a single \gls{toa} per observation with identical \gls{toa} uncertainties (as in our simulation settings), a small EFAC can be perfectly compensated by a larger EQUAD contribution.  
Therefore, in Figure \ref{fig:pp-wn+rn}, if we impose an a posteriori restriction on the prior for the $\log$ EQUAD parameter and build the PP-plot using only samples with $\log \EQUAD < -0.75$, the EQUAD term can no longer offset low EFAC values, and we obtain well-calibrated EFAC recovery.

\begin{table*}
    \centering
    \caption{Summary of the simulated data sets analysed in this work. 
    Frequencies in brackets are sub-bands of the same backend.
    If multiple backends are used, the observations are distributed evenly among them.
    We report the \glspl{toa} RMS before the augmentation from the EFAC and ECORR parameters are applied. 
    In the \gls{carma} and powerlaw analyses the maximum order of \gls{carma} components is set to $p_{\max} = 5$.}
    \label{tab:sim-prop}
    \begin{tabular}{l||cccc}
    \hline\hline
     & $\SBCsim$ & $\CRNsim$ & $\CRNDMsim$ & $\PLsim{\gamma}$ \\
    \hline
    $N_{\rm epoch}$                      & 412            & 610                  & 610         & 610 \\
    $\Tobs$ [yr]                 & 10        & 15          & 15 & 15 \\
    Frequencies [MHz]                  & [1300, 1500]   & [1300, 1500], 2200    & 1400, 2200  & 1400, 2200 \\
    ToA RMS [$\mu$s]                   & 1         & 1           & 1 & 1\\
    \hline
    Injected EFAC                               & prior          & 1 (1400), 1.2 (2200)  & 1           & 1 \\
    Injected $\log$ ECORR [$\mu$s]              & prior     & 1 (1400)          & -- & -- \\
    \hline
    TM marginalization                 & both & yes         & yes & yes \\
    \hline
    RN model                           & --             & CARMA(3,0)            & CARMA(1,0)  & PL \\
    \quad AR roots [yr$^{-1}$]                     & -- & $-e^{0.5} \pm e^2 i$, $-e^{1.5}$      & $-e^{0.5}$ \\
    \quad $\ln \sigma^2$ [$\mu$s$^2$]               & --             & 5                   & 0.5         & -- \\
    \quad $\gamma$                     & --             & --                    & --          & 2, 3, 4.33 \\
    \quad $\log A_{\rm yr}$                & --             & --                    & --          & $-13.06$, $-13.5$,
    $-14.17$ \\
    \hline
    DM model                           & --        & --  & CARMA(3,0) & -- \\
    \quad AR roots [yr$^{-1}$]                     & --             & --                    & $-e^{0.5} \pm e^{2} i, -e^{1.5}$ & -- \\
    \quad $\ln \sigma^2$ [$\mu$s$^2]$               & --        & --  & 5 & -- \\
    \hline\hline
    \end{tabular}
\end{table*}

\subsection{Powerlaw PSD recovery}

To demonstrate the flexibility of the \gls{carma} process modeling, we produce similar simulation suites but this time injecting Gaussian processes with truncated powerlaw \gls{psd} models.
We consider three $\PLsim{\gamma}$ settings, described in Table \ref{tab:sim-prop}, where we inject only an achromatic process with a powerlaw \gls{psd} of spectral index set to $\gamma$, truncated at low frequency to inject power above the fundamental frequency of the pulsar data, $1 / \Tobs$, and below $100$ nHz.
The injection is done using a pseudo-Fourier expansion with $f_k = k / (5 \Tobs), k \geq 5$.
We test even ($\gamma = 2$), odd ($\gamma = 3$) and fractional ($\gamma=13/3$) spectral indices, the latter corresponding to the spectral index expected for the stochastic signal produced by a population of supermassive black hole binaries on circular orbits, with dynamics driven by \gls{gw} radiation.
The amplitudes of the respective spectra are chosen such that the integrated power between $f_1 = 1 / \Tobs$ and $f_2 = 100$ nHz is the same for all spectral indices.

\begin{figure*}
    \centering
    \includegraphics[width=\linewidth]{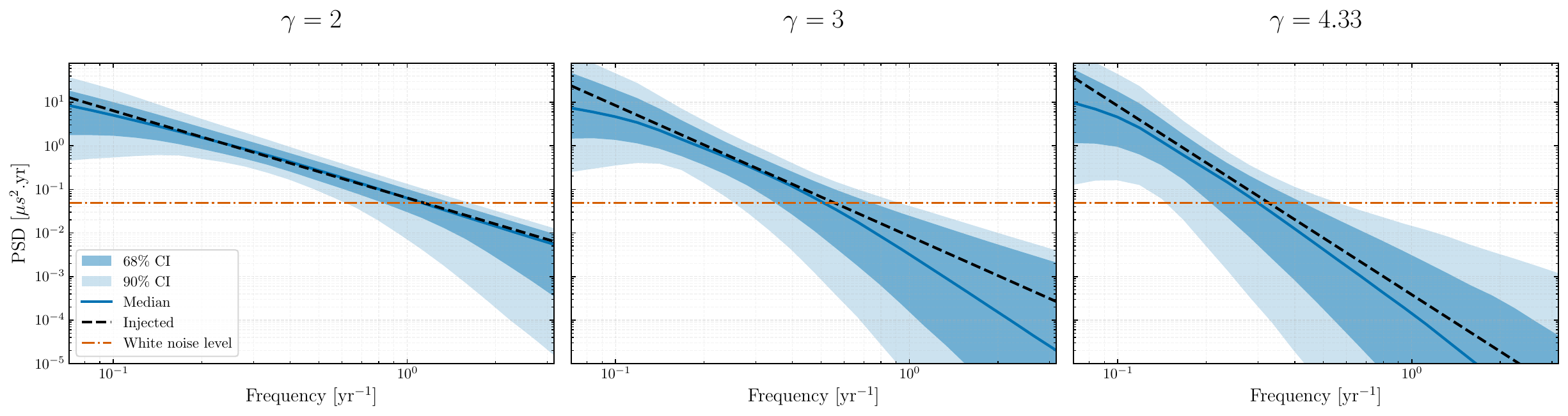}
    \caption{Data-marginalised posterior distributions of the \gls{psd} for the intrinsic red noise obtained from the 50 simulations of the $\PLsim{2}$ (left panel), $\PLsim{3}$ (middle panel) and $\PLsim{4.33}$ (right panel) simulation settings. 
    The injected powerlaw \gls{psd} functions are indicated by dashed black lines, while the 68\% and 90\% confidence intervals are shown in dark and light blue, respectively. 
    The \gls{psd} of the injected white noise component is shown as a horizontal dashed-dotted line for comparison.}
    \label{fig:dm-psd-pl}
\end{figure*}

We report the data-marginalized posterior distributions of the \gls{psd} functions for the three simulation sets in Figure \ref{fig:dm-psd-pl}, where we show only the recovery of the achromatic component.
As anticipated, the $\PLsim{2}$ posterior is in close agreement with the injected \gls{psd}, since a power law with $\gamma = 2$ corresponds to the asymptotic behaviour of \gls{carma} models with $p-q = 1$.
By contrast, a spectral index of 3 cannot be reproduced by the asymptotic slopes of \gls{carma} power spectra.
Nevertheless, for the $\PLsim{3}$ simulations (middle panel) we find that these power-law spectra can still be recovered within uncertainties.
We show that Gaussian \gls{carma} processes can accommodate such uneven spectra in two ways.
First, for the configuration explored here, power-law spectra with $\gamma = 3$ can be approximated reasonably well by asymptotes with spectral slopes of $2$ or $4$, since the red-noise contribution dominates the overall noise budget for only about one decade in frequency.
Second, the power-law behaviour can be captured by the transition regime of a \gls{carma} \gls{psd}.
For instance, placing the \gls{ar} roots of a $\CARMA{3}{1}$ process within the relevant frequency band yields a \gls{psd} that transitions smoothly from a flat to a steep spectrum with slope $4$ across that band.
This enables the injected power law of spectral index of 3 to be effectively reproduced.
Thanks to the marginalization over these two possibilities allowed by our pipeline, we find that \gls{carma} processes can indeed recover uneven power-law spectra, under the conditions considered here.
We observe comparable behaviour for the $\PLsim{4.33}$ case, although the uncertainties increase because the power-law spectrum dominates over the white-noise floor across a smaller frequency interval, close to $1/\Tobs$.

\section{Discussion\label{sec:discussion}}

The high flexibility of Gaussian \gls{carma} models demonstrated in the previous section is not the only benefit of this class of models.
Owing to their state-space representation, the likelihood evaluated by the Kalman recursion uses the exact covariance (see Eq. \eqref{eq:carma-autocov}) of the \gls{carma} model for the chosen orders and roots.
In contrast to the common Gaussian process modeling based on a truncated Fourier basis, which restricts the representation of spectral features to the band $[1/\Tobs, N_{\rm f}/\Tobs]$ with a fixed frequency resolution $1/\Tobs$, the likelihood evaluation enabled by \gls{carma} processes accounts for the exact \gls{psd} of the process, with no restriction on the modelled frequency range.
Any smoothness of the modelled \gls{psd} is thus not introduced by the likelihood evaluation itself, but determined solely by the chosen \gls{carma} orders, which fix the set of \gls{psd} functions that can be accurately modelled.

A second advantage is the potentially lower dimension of the latent space required by \gls{carma} models.
In the Fourier-basis approach, the number of basis functions, $2N_{\rm f}$, must grow linearly with $\Tobs$ at fixed maximum frequency.
By contrast, the dimension of the \gls{carma} state space is set by the order $p$, which controls the complexity of the spectral shape rather than the frequency band or $\Tobs$. 
For instance, the high-frequency behaviour $S(f) \propto f^{-2(p-q)}$ depends only on $p-q$, so power-law-like spectra with even spectral indices can be reproduced above a corner frequency at low order.
In addition, as illustrated in Sect.~\ref{sec:results}, \gls{carma} processes can model bump-like features in the \gls{psd} at a moderate cost in $p$.

\begin{figure*}
    \centering
    \includegraphics[width=\linewidth]{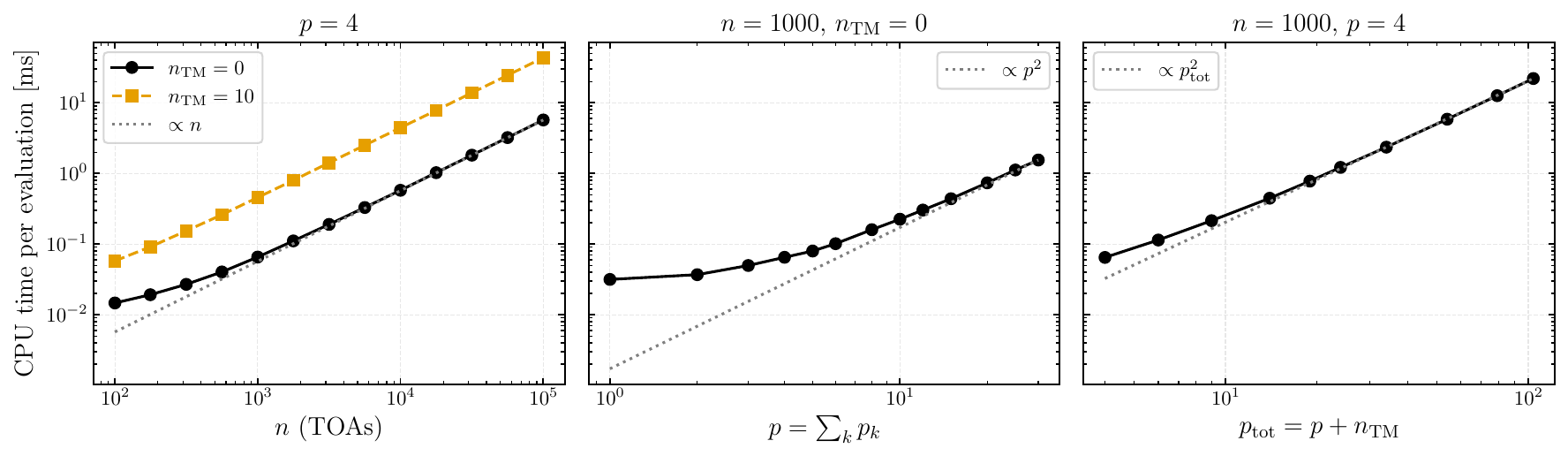}
    \caption{CPU time of one evaluation of the Kalman filter likelihood, as a function of the number of observations $n$ (left), of the \gls{carma} dimension $p$ (middle) and of the total state dimension $p_{\rm tot}=p+n_{\rm TM}$ (right). 
    Dotted lines show the expected scalings, anchored on the largest size. 
    Timings were obtained on a single core of an Apple M4 Pro.}
    \label{fig:benchmark}
\end{figure*}

Keeping the latent-space dimension low is essential for speeding up the analysis.
Indeed, in Figure~\ref{fig:benchmark}, we show the CPU time of one evaluation of the Kalman filter likelihood by $\SFTname$. 
The cost is linear in the number of observations $n$ (fitted slope $0.97$ without timing model and $0.99$ with $n_{\rm TM}=10$, fitted for $n\geq 1000$) and approaches a quadratic dependence on the state dimension, with slopes of $1.73$ in the \gls{carma} dimension $p$ (fitted for $p\geq 8$) and $1.98$ in $p_{\rm tot}=p+n_{\rm TM}$ (fitted for $p_{\rm tot}\geq 20$), in agreement with the expected $\mathcal{O}(n\,p_{\rm tot}^2)$ scaling.

A timing-model direction costs about as much as a \gls{carma} dimension (within $\sim 20\%$ at equal $p_{\rm tot}$), so that, for realistic values of $n_{\rm TM}$, the marginalisation over the timing model contributes more to the cost than the order of the \gls{carma} processes, which remains small. 
Since for most spectra, the order $p$ should not need to grow with the observation span, we expect this scaling to compare favourably with Fourier-basis Gaussian processes, whose number of frequencies must increase with the observing time span.
These timings were obtained on a single core of an Apple M4 Pro processor.

In the version of $\SFTname$ used in this work, the (diffuse) Kalman filter recursion is implemented in C and interfaced with the Python code via the \texttt{ctypes} library, which makes $\SFTname$ strictly CPU-bound.
In contrast, the \texttt{Argus} software presented in \citet{kimpson2025argus} implements the Kalman recursion in JAX \citep{jax2018github}, which allows it to run on GPUs, although the sequential nature of the recursion is expected to limit the achievable speed-up.
However, \texttt{Argus} can currently only model $\CARMA{1}{0}$ processes and does not handle, for example, timing-model errors.
To avoid duplicating efforts within the \gls{pta} community, merging the functionalities of $\SFTname$ into \texttt{Argus} would be beneficial.
This would provide a production-level alternative to the Gaussian-process based Python packages,  \texttt{enterprise} and \texttt{discovery}, which is needed to explore alternative approaches to analysing single-pulsar timing data and to enable independent checks of the current pipelines.

\section{Conclusions\label{sec:ccl}}

We have presented a state-space framework for the analysis of single-pulsar timing residuals in which the stochastic components of the data are modelled as Gaussian \gls{carma} processes of arbitrary orders. 
To infer the \gls{carma} orders and parameters jointly, we proposed a product-space MCMC sampler combined with parallel tempering. 
The likelihood is evaluated with a Kalman filter with a computational cost that scales linearly with the number of observations for a fixed state dimension, a behavior we verified through numerical experiments.
A ready-to-use Python software, $\SFTname$, implementing this state-space framework is publicly available on Github\footnote{\href{https://github.com/hquelquejay/treziad}{https://github.com/hquelquejay/treziad}}.
We showed how the framework can simultaneously account for epoch-correlated white noise, chromatic red noise and timing-model uncertainties, the latter being marginalised exactly through a diffuse initialisation of the filter.
Diffuse filtering implicitly adopts an improper uniform prior on the timing errors, consistent with standard pulsar timing noise analyses carried out within the Gaussian process framework.

We tested the well-functioning of our framework on realistic simulated datasets. We showed that the white-noise parameters are recovered without significant miscalibration, including when the timing model is marginalised through the diffuse Kalman filter. 
In two distinct simulation scenarios, where stochastic \gls{dm} variations are included or not together with intrinsic spin noise, we find that the injected \gls{psd} of the injected \gls{carma} components lies largely within the 68\% credible intervals of the inferred spectra.
Finally, we illustrated how \gls{carma} processes can reproduce power-law spectra of spectral indices $2$, $3$ and $13/3$ over the frequency range where they dominate the white noise.

Since our Bayesian framework marginalizes over the \gls{carma} order of the noise components, a very wide range of \gls{psd} can be modeled.
Moreover, the variety of these spectra can be captured by a latent space of very low dimensionality (typically $\lesssim 10$) for a given component. 
This allows for a rapid likelihood evaluation whose computational cost should scale at most linearly with the observation time.

But some limitations remain.
First, the flexibility of the \gls{psd} model remains limited by the maximum order of the \gls{carma} components considered in the analysis, and all \gls{psd} function cannot be properly fitted by \gls{carma} models.
In addition, our current diffuse-filter implementation relies on a numerical threshold to flag diffuse steps during the recursion. 
While the specific threshold chosen here is appropriate for the datasets considered, a more robust approach will be needed to extend our framework to real pulsar timing data, which may involve a larger number and greater complexity of timing-model components.

Nevertheless, we consider state-space models a promising alternative to current methods for accurately modeling the stochastic noise components of pulsar timing data.
Natural directions for future work include validating the method using real pulsar timing data and extending the approach to multiple pulsars, for which the \gls{gw} background induces spatial correlations that must be accounted for in the state-space modeling.

\section*{Data availability}

The Python package, $\SFTname$, used to generate the results presented in this manuscript is publicly available at \href{https://github.com/hquelquejay/treziad}{https://github.com/hquelquejay/treziad}.

\begin{acknowledgements}
HQL acknowledges support by the European Union’s H2020 ERC Advanced Grant ``PINGU'' (Grant Agreement No. 101142079).
LdM gratefully acknowledges the funding by the European Regional Development Fund
(ERDF) within the programme Research and Innovation - Grant Number ZS/2023/12/182075
and by the Deutsche Forschungsgemeinschaft (DFG, German Research Foundation) via grant
314838170, GRK 2297 MathCoRe.
Numerical computations were partly performed on the CC-IN2P3 (CNRS), in France.
The authors acknowledge the use of Claude (Anthropic) for assistance in text editing and code development.
The authors have reviewed all modifications and therefore assume full responsibility for the manuscript.

\textit{Softwares:} \textsc{numpy} \citep{harris2020array}, \textsc{scipy} \citep{2020SciPy-NMeth}, \textsc{Matplotlib} \citep{Hunter:2007}.
\end{acknowledgements}

\bibliographystyle{aa} 
\bibliography{biblio}{}

\appendix

\nolinenumbers

\section{Kalman recursion in the rotated basis}
\label{app:kalman}

Using the eigendecomposition $\A = \U\pLambda \U^{-1}$, the recursion is carried out entirely in the 
rotated state $\xtilde = \U^{-1}\x$, with rotated measurement vector 
$\btilde_i^{\dagger} = \bvec_i^{\:\dagger}\U$ and diagonal transition $\Ttilde_i = e^{\pLambda\Delta t_i}$. 
Since $\A$ may have complex eigenvalues, $\U$, $\pLambda$, and $\Ttilde_i$ are complex in general, and all covariances are Hermitian.
Denoting $\xtilde_{i|j} \equiv \mathbb{E}[\xtilde_i \mid \vec y_{1:j}]$ and 
$\Ptilde_{i|j} \equiv \mathrm{Cov}[\xtilde_i \mid \vec y_{1:j}]$ the conditional mean and covariance of 
the rotated state given observations up to time $j$, and denoting similarly $v_i \equiv y_i - \mathbb{E}[y_i \mid \vec y_{1:i-1}]$ and $F_i \equiv \mathrm{Var}(y_i \mid \vec y_{1:i-1})$ the 
innovation and its conditional variance, the predict-update Kalman recursion reads
\begin{align}
    v_i &= y_i - \btilde_i^{\dagger} \xtilde_{i|i-1}, 
    \qquad F_i = \btilde_i^{\dagger} \Ptilde_{i|i-1} \btilde_i + \sigma_{n,i}^2, \\
    \label{eq-app:update-from-innov}
    \xtilde_{i|i} &= \xtilde_{i|i-1} + \Ktilde_i v_i, 
    \qquad \Ptilde_{i|i} = \Ptilde_{i|i-1} - \Ktilde_i \left(\Ptilde_{i|i-1}\btilde_i\right)^{\dagger}, \\
    \label{eq-app:evol-step}
    \xtilde_{i+1|i} &= \Ttilde_i \xtilde_{i|i}, 
    \qquad \qquad  \Ptilde_{i+1|i} = \Ttilde_i \big(\Ptilde_{i|i} - \Vtilde\big) \Ttilde_i^{\dagger} + \Vtilde,
\end{align}
where $\Ktilde_i = \Ptilde_{i|i-1}\btilde_i/F_i$ is the Kalman gain.
The log-likelihood is then evaluated from $v_i$ and $F_i$ using Eq. \eqref{eq:conditional_density}. 
In this recursion, propagating $\Ptilde_{i|i}$ forward reduces to an element-wise rescaling of 
$(\Ptilde_{i|i} - \Vtilde)$, with each entry $(j,k)$ multiplied by $e^{(r_j + \bar{r}_k)\Delta t_i}$, 
before adding back $\Vtilde$.
This is obtained by combining the standard covariance update formula: $\Ptilde_{i+1|i} = \Ttilde_i \Ptilde_{i|i} \Ttilde_i^{\dagger} + \textrm{Cov}\:\vec{\tilde{\eta}}_i$, with Eq. \eqref{eq:cov-eta-in-V}, where we define the rotated process noise, $\vec{\tilde{\eta}}_i = \U^{-1} \vec\eta_i$.
The recursion is initialised from the stationary distribution,
\begin{equation}
\xtilde_{1|0} = \vec 0, \qquad \Ptilde_{1|0} = \Vtilde,
\end{equation}
where $\Vtilde$ is the rotated stationary covariance, whose expression for \gls{carma} components is given in Eq.~\eqref{eq:Vtilde-for-carma}. 

When timing-model parameters are marginalised over (Section~\ref{subsec:tm-errors}), the state is augmented with one static dimension per retained design-matrix column, $\xtilde = (\xtilde_{\rm CARMA}, \vec\epsilon_{\rm TM})$. 
On this block the transition is the identity, there is no process noise, and no rotation is applied. The flat prior on $\vec\epsilon_{\rm TM}$ is improper, so the initial covariance is, $\Ptilde_{1|0} = \Pstar{} + \kappa \Pinf{}$ with $\kappa \to +\infty$, where $\Pstar{}$ contains the stationary \gls{carma} blocks $\Vtilde$ and $\Pinf{}$ is the identity on the timing-model directions and zero elsewhere. 
Following \cite{koopman2003diffuse}, $\Pstar{}$ and $\Pinf{}$ are propagated separately, without ever instantiating an infinite covariance. At each observation, we define
\begin{align}
    \Mstar{,i} &= \Pstar{,i|i-1}\,\btilde_i, & \Fstar{,i} &= \btilde_i^{\dagger} \Mstar{,i} + \sigma_{n,i}^2, \\
    \Minf{,i} &= \Pinf{,i|i-1}\,\btilde_i, & \Finf{,i} &= \btilde_i^{\dagger} \Minf{,i} .
\end{align}
If $\Finf{,i} > 0$, the observation constrains a diffuse direction, and the correction obtained by expanding the standard update to leading order in $\kappa^{-1}$ is \citep{exactDiffuseKoopman}
\begin{align}
    \xtilde_{i|i} &= \xtilde_{i|i-1} + \frac{\Minf{,i}}{\Finf{,i}}\, v_i, \qquad
    \Pinf{,i|i} = \Pinf{,i|i-1} - \frac{\Minf{,i} \Minf{,i}^{\dagger}}{\Finf{,i}}, \\
    \Pstar{,i|i} &= \Pstar{,i|i-1} - \frac{\Mstar{,i} \Minf{,i}^{\dagger} + \Minf{,i} \Mstar{,i}^{\dagger}}{\Finf{,i}}
    + \frac{\Fstar{,i}}{\Finf{,i}^{2}}\, \Minf{,i} \Minf{,i}^{\dagger}.
\end{align}
This step removes exactly one dimension from the diffuse subspace. If $\Finf{,i} = 0$ (hence $\Minf{,i} = \vec 0$), the standard update of Eq.~\eqref{eq-app:update-from-innov} is applied to get $\Pstar{,i|i}$ and $\Pinf{,i}$ is left unchanged. 

The prediction step of Eq.~\eqref{eq-app:evol-step} applies unchanged to $\Pstar{,i+1|i}$, with $\Ttilde_i$ and $\Vtilde$ extended to the timing-model block by the identity and by zero, respectively. 
Since $\Pinf{}$ is supported on the timing-model block, where $\Ttilde_i$ is the identity, it remains unchanged during prediction.
The diffuse phase ends once all $\nTM$ diffuse directions have been resolved, that is, when $\Pinf{} = \textbf{0}$. 
The filter then goes back to the standard recursion. 

We note that the condition $\Finf{,i} > 0$ is not numerically well defined. 
In practice, we impose a numerical cutoff on $\Finf{,i}$ of $10^{-10}$ to flag diffuse steps. 
We verified that, with this choice, the resulting likelihood evaluations were stable and agreed, as expected, with those from the standard Kalman filter applied to the timing residuals data after performing an orthogonal projection onto the timing-model subspace spanned by the pulsar design matrix \citep[see][for more details on the effect of timing model error marginalization]{2014PhRvD..90j4012V,2019PhRvD.100j4028H}.
Nevertheless, this was confirmed numerically only for the datasets examined in this study. 
We consider the use of this arbitrary numerical cutoff to be the main limitation of our implementation, as it could yield inaccurate likelihood estimates for larger datasets or for different choices of the timing-model design matrix. Other
 implementation strategies may therefore be required to ensure a robust timing-model marginalization in the state-space framework.

\section{Epoch-correlated noise in state-space model}
\label{app:ecorr}

In this appendix, we provide some analytic expressions for the rotation and rotated noise matrices of Eq. \eqref{eq:N-diagonalization}.
In the general case of an epoch, $e$, containing $n_e$ sub-band \glspl{toa}, the noise covariance matrix takes the form:
\begin{equation}
    \label{eq:N-with-2-toas}
    \Ne = \textbf{D}_e + \ECORR_{b(e)}\,\mathbf{1}_{n_e}\mathbf{1}_{n_e}^{\dagger},
\end{equation}
with $\textbf{D}_e \equiv \operatorname{diag}\bigl(\sigma_{e,1}, \ldots,\sigma_{e,n_e}\bigr)$ and $\mathbf{1}_{n_e} = (1 \dots 1)^\dagger$.
The eigenvalues, $\lambda$, of such perturbed diagonal matrices are known to verify the secular equation \citep{doi:10.1137/1015032}:
\begin{equation}
    \label{eq:secular-eq}
    1 + \ECORR_{b(e)} \sum_{i=1}^{n_e} \frac{1}{\sigma_{e, i} - \lambda} = 0,
\end{equation}
from which one can read that the (ordered) eigenvalues verify $0 < \sigma_{e, 1} < \lambda_1 < \dots < \sigma_{e,n_e} < \lambda_{n_e}$, where we assume, without loss of generality, the measurement noise to be ordered.
In addition, since $\textbf{D}_e$ is a diagonal matrix, the eigenvectors $\vec X_i$ of $\Ne$ must verify:
\begin{equation}
    \label{eq:N-eigenvectors}
    \vec X_i \propto \begin{pmatrix}
        \frac{1}{\sigma_{e,1} - \lambda_i} \\
        \vdots \\
        \frac{1}{\sigma_{e,n_e} - \lambda_i}.
    \end{pmatrix}
\end{equation}
Therefore, once the eigenvalues are evaluated, one can use Eq. \eqref{eq:N-eigenvectors} and normalize the obtained eigenvectors and concatenate the latter to obtain $\Rote^\dagger = (\vec X_1 \dots \vec X_{n_e})$.
We note that these expressions assume that the measurement errors of the epoch's \glspl{toa} are distinct, which is always realized in practice.

When $n_e = 2$, solving Eq. \eqref{eq:secular-eq} is straightforward and gives
\begin{equation}
    \lambda_{2, 1} = \ECORR_{b(e)} + \bar{\sigma}_e \pm \sqrt{\ECORR_{b(e)}^2 + \Delta\sigma_e^2},
\end{equation}
introducing $\bar{\sigma}_e = (\sigma_{e,1} + \sigma_{e,2})/2$ and $\Delta\sigma_e = (\sigma_{e,1} - \sigma_{e,2})/2$. 
Thus, we have $\tNe = \operatorname{diag}(\lambda_1, \lambda_2)$.
For the unit eigenvectors, since $\Ne$ is a symmetric $2\times2$ matrix, they read $X_1 = (-\sin \theta \; \cos \theta)^\dagger$, $X_2 = (\cos \theta \; \sin \theta)^\dagger$, where $\cos\theta$ and $\sin\theta$ can be evaluated using: $\cos 2\theta = \Delta \sigma_e/\sqrt{\ECORR_{b(e)}^2 + \Delta\sigma_e^2}$.
We note that as opposed to the previous paragraph, these expressions generalize to the case where $\sigma_{e, 1} = \sigma_{e, 2}$.

\section{Smoothing\label{app:smoothing}}

The Kalman filter used for the likelihood evaluation estimates the state at each observation time using only the observations up to that time. However, since the \gls{carma} processes are correlated in time, later observations also carry information about earlier states. 
The smoother exploits this information by estimating the state at each time conditioned on the whole dataset:
\begin{equation}
    \xtilde_{i|n} \equiv \mathbb{E}\!\left[\xtilde_i \mid \vec{y}_{1:n}\right], \qquad
    \mathbf{P}_{i|n} \equiv \mathrm{Cov}\!\left[\xtilde_i \mid \vec{y}_{1:n}\right].
\end{equation}
This is obtained by a backward pass over the quantities stored by the forward filter, and yields, at every time, the mean and covariance of the state given all the observations \citep{rauch1965maximum,DurbinKoopmanBook2012}. 
Its cost is of the same order as that of the filter, linear in the number of observations, so that it adds little to the cost of a likelihood evaluation. 
The smoother extends to the diffuse initialisation of Section~\ref{subsec:tm-errors}, required to account for the timing-model errors \citep[see Section 5.3 of ][for a complete description of the exact initial state smoothing algorithm]{DurbinKoopmanBook2012}, and to the epoch-correlated noise through the epoch rotations described in Section~\ref{sec:wn-modeling}.

\begin{figure*}
    \centering
    \includegraphics[width=0.95\linewidth]{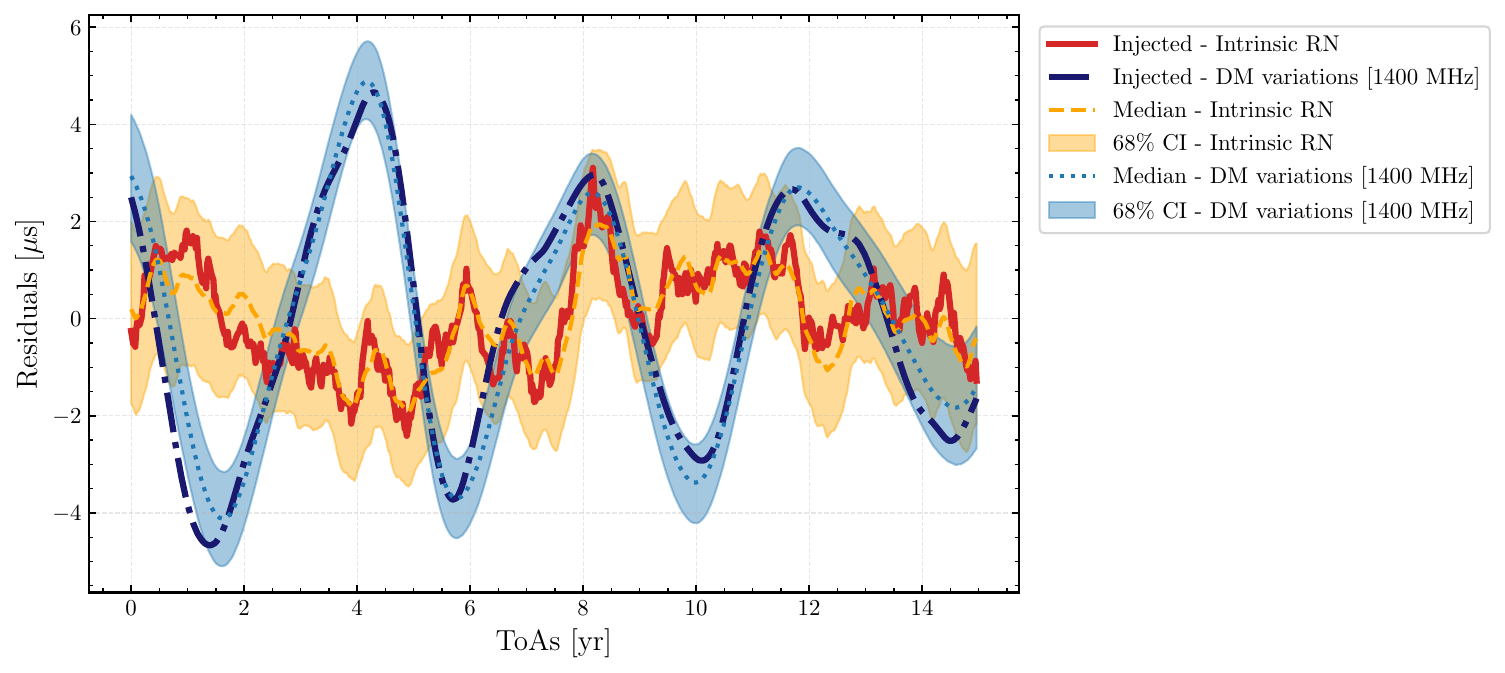}
    \caption{Reconstruction of the intrinsic and \gls{dm} variations (at 1400 MHz) via the smoothing algorithm for one of the $\CRNDMsim$ simulation. The median and 68\% confidence intervals are derived from 500 posterior samples.}
    \label{fig:smoothing}
\end{figure*}

For fixed \gls{carma} parameters and orders, applying the measurement vector of each model component (spin noise, \gls{dm} variations, timing-model errors) to its smoothed state gives the mean and uncertainty of the contribution of that component to the timing residuals at each observation time. 
Visualizing these contributions shows what the fitted model estimates each process contributed over time, together with the corresponding uncertainties.
This is the state-space analogue of the conditional mean used to reconstruct signals in the Gaussian-process framework \citep{2006gpml.book.....R}.

Figure~\ref{fig:smoothing} shows the reconstruction for one \CRNDMsim ~simulation, based on 500 sets of \gls{carma} parameters and orders drawn from their MCMC posterior samples.
Despite their superposition in the observed timing residuals, the intrinsic red noise and DM variations can be reconstructed separately by the smoother, with different levels of accuracy. 
The DM variations, which have the largest amplitude, are recovered closely, with narrow uncertainty intervals and an injected realisation lying mostly within the 68\% credible interval. 
The intrinsic red noise has a smaller amplitude, and its median reconstruction captures the slow variations but not the faster fluctuations of the injected realisation.
This is expected, since at these frequencies, the power of the red noise lies below the white-noise level (Figure~\ref{fig:dm-psd-rn+dm}), so that the data carry little information on these fluctuations.
Its uncertainty band is also generally wider than that of the DM variations.

\end{document}

%% file: commands.tex
\newcommand{\dd}{\mathrm{d}}
\newcommand{\R}{\ensuremath{\mathbb{R}}}
\newcommand{\E}[1]{\ensuremath{\mathbb{E}}\left[#1\right]}

\newcommand{\Oc}{\mathcal{O}}

\newcommand{\CARMA}[2]{\mathrm{CARMA}(#1, #2)}

\newcommand{\PA}{P_{\rm A}}
\newcommand{\PM}{P_{\rm M}}

\newcommand{\A}{\textbf{A}}

\newcommand{\V}{\textbf{V}}
\newcommand{\T}{\textbf{T}}
\newcommand{\Ttilde}{\tilde{\textbf{T}}}
\newcommand{\x}{\vec x}
\newcommand{\e}{\vec e}
\newcommand{\bvec}{\vec b}
\newcommand{\veta}{\vec \eta}
\newcommand{\gDM}{g_{\rm DM}}

\newcommand{\pLambda}{\pmb{\Lambda}}
\newcommand{\U}{\textbf{U}}
\newcommand{\xtilde}{\vec{\texttt{x}}}
\newcommand{\btilde}{\vec{\texttt{b}}}
\newcommand{\Ktilde}{\vec{\texttt{K}}}
\newcommand{\Ptilde}{\pmb{\texttt{P}}}
\newcommand{\Vtilde}{\pmb{\texttt{V}}}
\newcommand{\Fstar}[1]{F_{\star#1}}
\newcommand{\Finf}[1]{F_{\infty#1}}
\newcommand{\Mstar}[1]{\vec{\texttt{M}}_{\star#1}}
\newcommand{\Minf}[1]{\vec{\texttt{M}}_{\infty#1}}
\newcommand{\Pstar}[1]{\pmb{\texttt{P}}_{\star#1}}
\newcommand{\Pinf}[1]{\pmb{\texttt{P}}_{\infty#1}}

\newcommand{\nTM}{n_{\rm TM}}
\newcommand{\thetaTM}{\vec \theta_{\rm TM}}
\newcommand{\epsTM}{\vec \epsilon_{\rm TM}}
\newcommand{\thetaTMtrue}{\vec \theta_{\rm TM}^{\rm \: (true)}}
\newcommand{\MTM}{\textbf{M}_{\rm TM}}
\newcommand{\EFAC}{\mathcal{E}}
\newcommand{\EQUAD}{\mathcal{Q}}
\newcommand{\ECORR}{\mathcal{J}}
\newcommand{\Ne}{\textbf{N}_e}
\newcommand{\tNe}{\tilde{\textbf{N}}_e}
\newcommand{\Rote}{\textbf{R}_e}
\newcommand{\dDM}{\delta\text{DM}}

\newcommand{\Tobs}{T_{\rm obs}}

\newcommand{\thetacarma}{\vec\theta_{\rm c}}
\newcommand{\thetanocarma}{\vec\theta_{\rm \Bar{c}}}

\newcommand{\SFTname}{\texttt{treziad}}
\newcommand{\Nsim}{N_{\rm sim}}
\newcommand{\SBCsim}{\texttt{SBC}}
\newcommand{\CRNsim}{\texttt{CaRN}}
\newcommand{\CRNDMsim}{\texttt{CaRN+DMv}}
\newcommand{\PLsim}[1]{\texttt{PL}(#1)}

%% file: macros/macro.tex
\newcommand{\NsimWNSBC}{500}
\newcommand{\pvalueSBCEFACTM}{0.414}
\newcommand{\pvalueSBCECORRTM}{0.076}
\newcommand{\pvalueSBCEFAC}{0.475}
\newcommand{\pvalueSBCECORR}{0.091}